\documentclass[final,3p,times,authoryear]{elsarticle}
\usepackage{graphicx}
\usepackage{epsfig}
\usepackage{amssymb}
\usepackage{amsmath}
\usepackage{multirow}
\usepackage{color}
\usepackage{import}
\usepackage{booktabs}

\usepackage{subcaption}

\usepackage{bm}
\usepackage{dsfont}
\usepackage{array}
\newcolumntype{M}[1]{>{\centering\arraybackslash}m{#1}}

\usepackage[dvipsnames]{xcolor}

\newcommand{\old}[1]{{\color{magenta}{#1}}}

\usepackage{transparent}
\usepackage{nfontdef}

\newcommand{\ignore}[1]{}

\journal{Elsevier}

\begin{document}

\begin{frontmatter}

\title{Probabilistic Identification of Full-Scale Post-Tensioned Concrete Beams from Laboratory and Outdoor Load Tests}

\author[k132]{Maty\'a\v{s} Ratislav}
\author[k132]{Eli\v{s}ka Ko\v{c}kov\'a}
\author[k132]{Jan~S\'ykora\corref{auth}}
\ead{jan.sykora.1@fsv.cvut.cz}

\cortext[auth]{Corresponding author. \old{Tel.:~+420-2-2435-4481;
fax~+420-2-2431-0775}}

\address[k132]{Department of Mechanics, Faculty of Civil Engineering,
  Czech Technical University in Prague, Th\'{a}kurova 7, 166 29 Prague
  6, Czech Republic}

\begin{abstract}
In this study, we present a probabilistic calibration framework for identifying the material and model parameters of full-scale post-tensioned concrete beams. The research is based on an experimental program focused on verifying the behavior of high-strength concrete structures for nuclear power plants and developing their digital twins. The experiments included short-term four-point bending tests  under laboratory conditions, as well as long-term monitoring of creep and the influence of the external environment at an outdoor testing site. To overcome the high computational demands of the nonlinear finite element model, a surrogate model based on sparse polynomial chaos with hyperbolic truncation was developed. A subsequent global sensitivity analysis using additive Sobol' indices revealed that more than 95~\% of the total response variance is governed by only ten key model parameters. Bayesian inference using Markov chain Monte Carlo was first successfully verified on synthetic data and subsequently applied to real experimental measurements.

\end{abstract}
\end{frontmatter}

\section{Introduction}\label{sec:intro}

To accurately predict the response of concrete structures, it is essential to have properly calibrated material models. These mathematical frameworks, such as concrete damage plasticity (CDP), see~\cite{Bazant:2002:JEM,Ayhan:2013:ES},  and the lattice discrete particle model (LDPM), see~\cite{Cusatis:2011:CCC,Wang:2024:CS}, depend on material parameters controlling tensile cracking, compressive crushing, and damage evolution. Conventionally, experimental stress-strain data are used for manual fitting (a trial-and-error procedure) or single-point optimization (such as non-linear least-squares) to obtain the optimal set of material parameters. Unfortunately, deterministic methods struggle with ill-posed inverse problems and are unable to capture material scatter or modeling uncertainties. Probabilistic methods offer a promising alternative to overcome these limitations.  One of the most widely used probabilistic approaches is Bayesian inference, see~\cite{Zhang:2011:PEM,Ke:2021:CBM,Marzouk:2009:JCP}, which updates the prior knowledge of the parameters with experimental data through a likelihood function to obtain their joint posterior probability distribution. In addition to the parameter estimates, the posterior thus quantifies their uncertainties and mutual correlations. This method also has its disadvantages, which are mainly caused by high-dimensional and multi-modal posterior spaces. Due to the inability to evaluate the integral normalization evidence analytically in Bayesian formula, several computational methods, such as Markov chain Monte Carlo (MCMC) methods, including Metropolis-Hastings~(\cite{Janouchova:2021:ES,Chen:2021:CBM,Kucerova:2023:CMAME}), delayed rejection adaptive Metropolis~(\cite{Huang:2022:CBM}), and transitional MCMC~(\cite{Pyrialakos:2025:CS}), have been introduced to obtain representative posterior samples. 

Those sampling algorithms need to evaluate a likelihood function that incorporates a calibrated numerical model millions of times to ensure proper posterior chain convergence. Running high-fidelity material models, such as LDPM or CDP, is computationally prohibitive, often requiring hours for a single evaluation or weeks to months for complete posterior ensembles. To accelerate this process, computational surrogate models have been introduced into the probabilistic calibration frameworks. One of the most widely used surrogate techniques is polynomial chaos expansion (PCE), which replaces heavy computational models by expanding their response components over a set of multivariate orthogonal basis functions, see~\cite{Ghanem:2003,Matthies:2005:CMAME,Xiu:2002:SIAM}. Since the polynomial basis functions are orthogonal with respect to the input probability density, the total response variance can be decomposed analytically. Global Sobol' sensitivity indices can be derived directly from the polynomial expansion coefficients without requiring additional numerical simulations. Another option is to use feedforward neural networks as high-speed emulators, which learn and predict the parameterized non-linear strain–stress laws across structural length scales in a multiscale Bayesian updating framework, see~\cite{Li:2022:NPJ,Chen:2026:CMES}.  Multi-fidelity approaches offer to pair computationally rapid single-material-point (low-fidelity) representations with detailed, full-specimen (high-fidelity) finite element models, see~\cite{Guo:2025:AEI,Kucerova:2023:CMAME}. This coupling identifies sparse surrogate topologies without excessive computational overhead. Consequently, it drastically reduces the expensive high-fidelity evaluations needed to map the joint posterior parameter distributions.

The above-mentioned approaches have so far been applied primarily to the calibration of material models at the level of material tests or small specimens and with a limited number of parameters, see~\cite{Wendner:2015:MS,Markovich:2011:FEAD}. Calibration of a numerical model of an entire structural member, whose response is simultaneously influenced by nonlinear behavior under short-term loading (crack initiation and propagation, bond between reinforcement and concrete) as well as long-term processes (creep, shrinkage, loss of prestress, and environmental effects), is significantly less common, see~\cite{Janouchova:2021:ES,Kucerova:2023:CMAME}. Such a model is, however, an essential basis for a digital twin of the structure, i.e., a numerical model that is continuously updated with the monitoring data accumulating throughout the structure's lifetime, enabling the prediction of its future behavior while accounting for corresponding uncertainties. Probabilistic calibration is particularly well-suited for a digital twin because, in addition to estimating parameters, it also provides their uncertainties and mutual correlations, and it can be repeated whenever new measurements become available.
To support the development of highly durable concrete structures for nuclear power plants, see~\cite{Bamonte:2014:ISFE,Bouhjiti:2020:NED,Gardner:2018:CSCM}, this study evaluates a series of laboratory measurements performed on structural mock-ups. Although the preliminary goal of these tests was to verify the suitability of the mix and validate the manufacturing technologies, the primary focus of this research is the comprehensive verification of the structural behavior. Specifically, the objective of this study is to develop and validate a probabilistic calibration method, representing the first step toward creating a digital twin of post-tensioned concrete structures. The method is demonstrated using a relatively complex full-scale numerical model of a beam that combines a moisture transport model with a mechanical model incorporating creep and damage in concrete, reinforcement plasticity, and reinforcement–concrete bond.

The article is structured as follows: Section 2 introduces the experimental testing program that includes short-term four-point bending and long-term sustained loading tests. Section 3 describes the numerical model employed in this study. Section 4 presents the probabilistic calibration framework. It covers the construction and cross-validation of the sparse PCE-based surrogate model, global sensitivity analysis to identify the most influential material and environmental parameters, formulation of the likelihood function, verification of the methodology using synthetic benchmark data, and calibration of the model against up-to-date experimental observations. Finally, Section 5 summarizes the primary findings and provides concluding remarks.

\section{Experimental measurements}\label{sec:experiments}

This section provides a brief overview of the experimental program, which involves testing a series of concrete beams. The geometry and configuration of the test concrete beams were designed to achieve maximum representativeness of real-world structures and also to respect the limitations of the loading equipment and spatial capacities of the experimental laboratories of the Czech Technical University in Prague (CTU). For this reason, a concrete beam length of 11.1~m with a T cross-section of 0.5 m overall height was selected. The width of the upper flange is 0.5 m, and the thickness of the web is 0.2 m. All test concrete beams were post-tensioned with a single two-strand tendon (strand diameter 15.7~mm). The selected cross-sectional dimensions allow for the use of a standard concrete mix with a conventional aggregate fraction, while simultaneously ensuring that the ultimate limit state can be reached within the capacities of the available loading equipment. The static scheme, the positions of the tendon and the conventional reinforcement, and the geometry of the beams are shown in Fig.~\ref{MR:fig:schema}.

The experimental program comprises a total of three concrete beam series differing in their reinforcement. Each series consists of four identical test beams, three of which were subjected to a short-term loading tests up to failure, while the fourth one was subsequently subjected to the long-term test. 

\begin{itemize}
    \item Series \#1: Concrete beams with bonded post-tensioning. The two-strand tendon is grouted with cement mortar. In the constant-moment region, the tension zone contains no conventional reinforcement.

    \item Series \#2: Concrete beams with unbonded post-tensioning. The two-strand tendon is provided with a protective gel that offers corrosion protection but does not create a bond between the tendon and the surrounding concrete. The advantage of this system is the possibility of rectifying the prestressing force or replacing the tendon during the structure's service life. Analogously to Series \#1, conventional reinforcement is absent from the tension zone within the constant-moment region. This concept represents an extreme limit case designed primarily for analyzing the structure's ultimate response.

    \item Series \#3: Concrete beams with unbonded post-tensioning (identical execution of the unbonded tendon with protective gel as in Series \#2). To achieve a more realistic structural behavior, the tension zone within the constant-moment region is supplemented with conventional reinforcement (three reinforcing bars of 10~mm diameter). This modification favorably influences the flexural stiffness of the beam, limits crack development, and thus better approximates the behavior of real structures.
\end{itemize}

\begin{figure}[ht]
    \centering
    \begin{subfigure}{0.5\columnwidth}
        \centering
        \includegraphics[width=\linewidth]{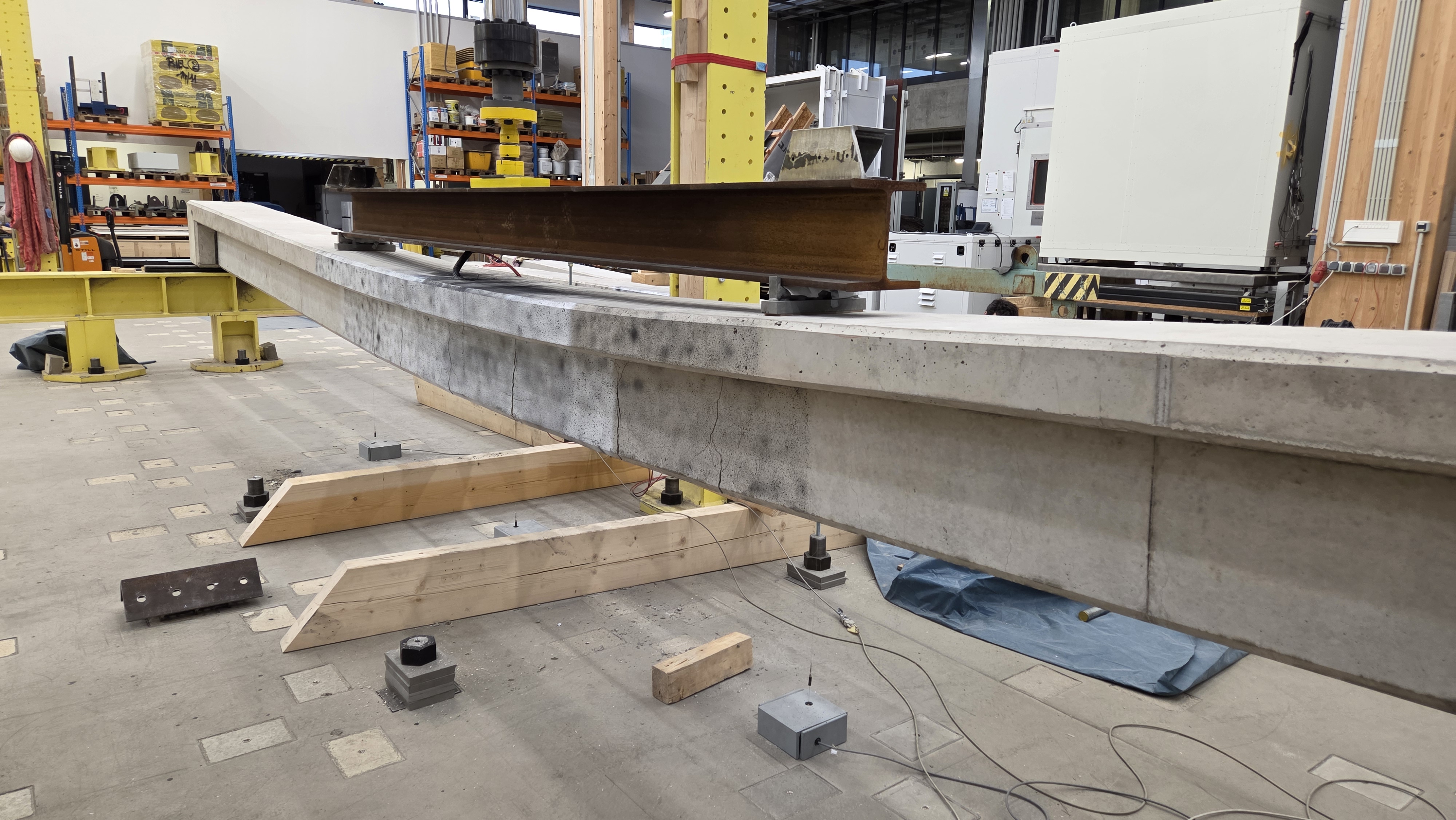}
        (a)
    \end{subfigure}
    \hfill
    \begin{subfigure}{0.38\columnwidth}
        \centering
        \includegraphics[width=\linewidth]{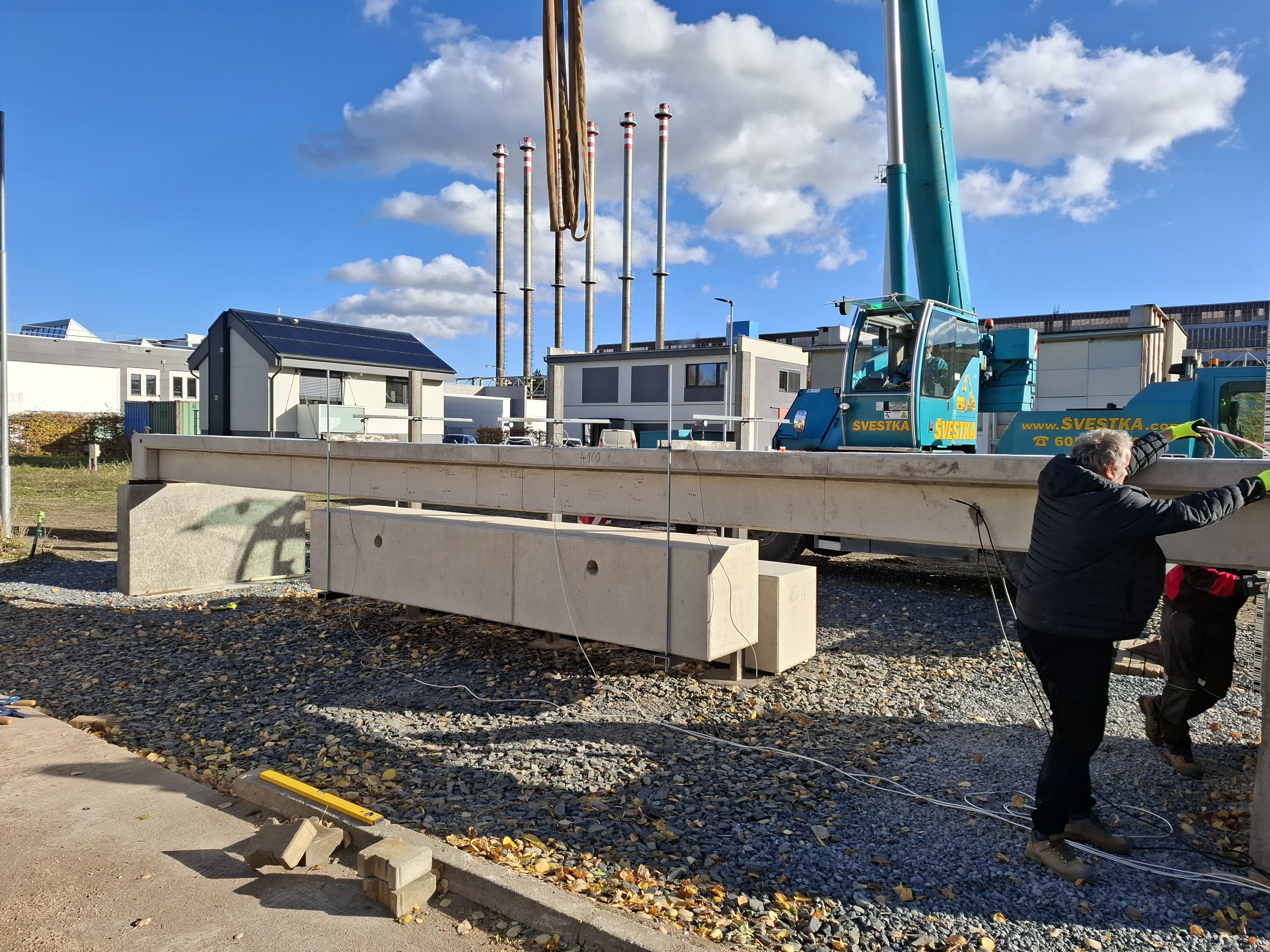}
        (b)
    \end{subfigure}
    \caption{Mock-up experimental program: (a) short-term test, (b) long-term test. }
    \label{fig:testing}
\end{figure}

The experimental program combined short-term and long-term tests on the investigated beams. In the laboratory phase, the beams were loaded using a four-point bending testing machine; in the constant-moment region, crack propagation and the overall relationship between deflection and load were monitored, see Fig.~\ref{fig:testing}(a). In each series \#1--\#3, three beams were loaded to the stabilized cracking stage, unloaded to the minimum level, and subsequently reloaded until collapse or until excessive deflection of approximately 500~mm was reached. The beams designated for long-term testing were subjected exclusively to an initial loading cycle in the laboratory, which was continued until a stabilized cracking state was reached. After unloading, the specimens were transferred to an outdoor testing area at the CTU experimental laboratories, where sustained loading was applied using suspended gravitational weights, as shown in Fig.~\ref{fig:testing}(b).

\section{Numerical model}\label{sec:conmodel}

\begin{figure}[ht]
    \centering
    \def\svgwidth{\columnwidth}
    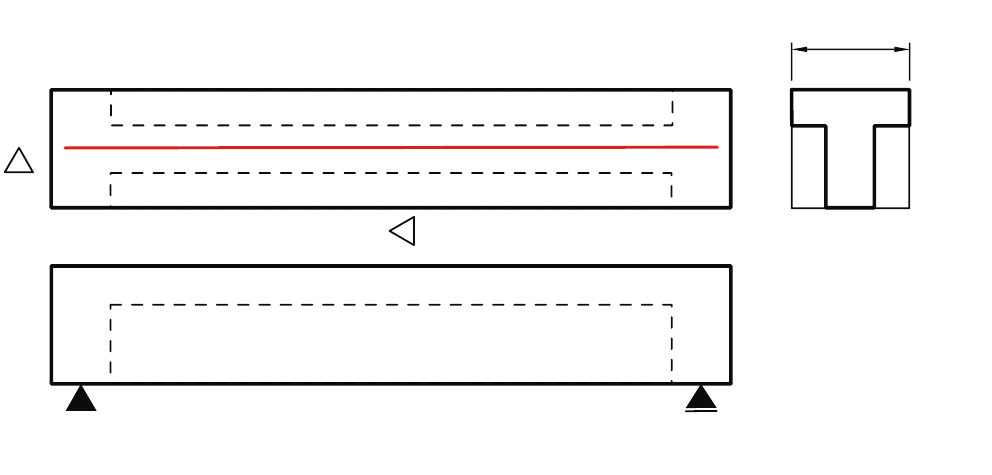
    \caption{Schematic of the modeled beam geometry (not to scale; all dimensions in meters).}
    \label{MR:fig:schema}
\end{figure}

This section describes a detailed numerical model of an actual post-tensioned concrete beam with a T-shaped cross-section and conventional reinforcement, which is subjected to the short-term and long-term loads and environmental effects. The model corresponds to the beams of the series \#1. Both the geometry and the loading sequence (including the timing of load application relative to the age of the concrete beam) were specified in the numerical model to correspond to the experimental setup, see Fig.~\ref{MR:fig:schema}. The model contains only minor simplifications, whose effect on the response of the beam under the considered load is negligible. Individual simplifications are listed in the relevant sections below. To reduce overall computational complexity, the finite element model uses two planes of symmetry, i.e., only one-quarter of the beam is modeled.

The multiphysics analysis was performed using a staggered solution algorithm: at each time step, the unsteady moisture transport problem is solved first, and the resulting moisture field is then passed as an external field to the nonlinear quasi-static mechanical analysis. Both subproblems are defined for the same time discretization. The coupled problem was solved using the OOFEM finite element solver, see~\cite{Patzak:2012:AP}. The analysis includes 195 time steps from $t = 0$ to $t = 148$ days, with the time step adaptively refined in the vicinity of loading events. The time $t$ in this section refers to the time elapsed since the start of the simulation, which begins 15 days after the casting. Therefore, the age of the concrete is $t + 15$ days. Within the material model, this concrete age is represented by the equivalent hydration time $t_{\text{e}}$ and governs the evolution of the compliance function $J(t,t')$.

\subsection{Moisture transport model}
\label{MR:sec:MTM}

A finite element model was developed to perform the moisture transport analysis of the structural segment. The computational domain is discretized using 1602 nodes, each possessing a single degree of freedom corresponding to the relative humidity, $h$~[-]. The geometry was represented by 725 linear hexahedral (brick) elements with a side length of 1~cm in the plane of the cross-section, spanning the entire length of the model in the longitudinal direction. This simplification was permissible because moisture transport through the end faces of the beam is neglected, as is the change in cross-section in the anchorage zone. The governing equation for the nonstationary moisture diffusion process is given by:
\begin{equation}
    k(h)\frac{\partial h}{\partial t} = \nabla \cdot \left[ c(h) \nabla h \right]
\end{equation}
where $k(h)$ is the moisture capacity, defined as the derivative of water content with respect to humidity, $k(h) = \frac{\partial w}{\partial h}$, and $c(h)$ is the moisture diffusivity. 
The material model further adopts a linear sorption isotherm, relating the water content to relative humidity as $w=\kappa h$, where $\kappa$ is the constant moisture capacity. The moisture diffusivity $c(h)$  follows the K\"unzel two-phase formulation, see~\cite{Kunzel:1995}, defined as:
\begin{equation}
\label{eq:KunzelPerm}
    c(h) = \eta(T) \cdot D_w(h) \cdot \frac{\partial w}{\partial h} + \frac{\delta_a(T)}{\mu} \cdot p_{\text{sat}}(T) ,
\end{equation}
where $\mu$ is the water vapor diffusion resistance factor, $T$ is the temperature, $\eta(T)$ is the temperature-dependent viscosity ratio calculated according to Gawin's formula, $\delta_a(T)$ is the water vapor diffusion coefficient in air, $p_{\text{sat}}(T)$ is the saturation water vapor pressure, and $D_w(h)$ denotes the capillary transport coefficient, calculated as
\begin{equation}
    D_w(h) = 3.8 \cdot \left(\frac{Abs}{w_f}\right)^2 \cdot 10^{q_c\left(\frac{w(h)}{w_f} - 1\right)} .
\end{equation}
Here, $Abs$ is the water absorption coefficient, $q_c$ is the capillary transport coefficient exponent, and $w_f$ is the free water saturation content. For further details on the material model, see \cite{Havlasek:2014, Kunzel:1995}.

\begin{figure}[h]
  \centering
  \begin{subfigure}[b]{0.45\linewidth}
    \centering
    \includegraphics[width=\linewidth]{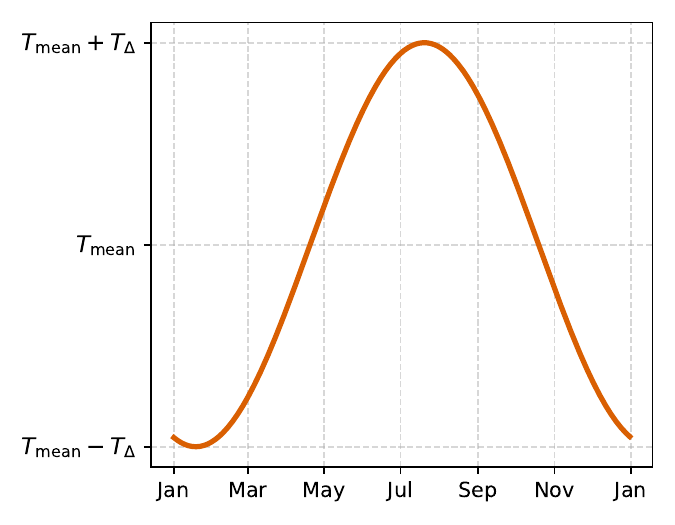}
    \caption{}
    \label{fig:temperature}
  \end{subfigure}
  \hfill
  \begin{subfigure}[b]{0.45\linewidth}
    \centering
    \includegraphics[width=\linewidth]{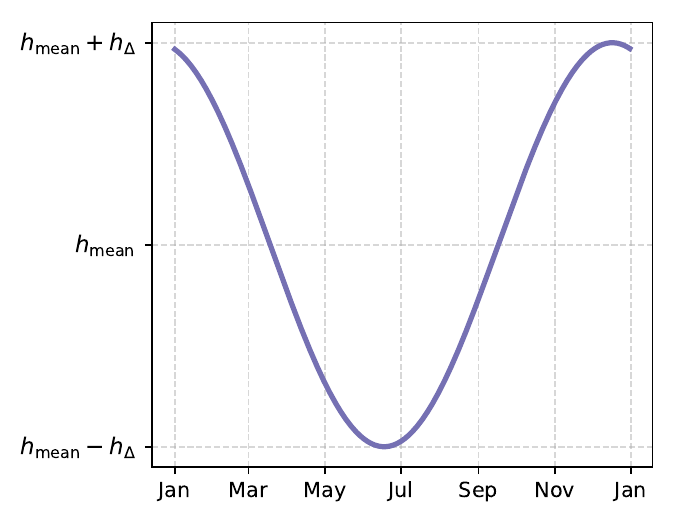}
    \caption{}
    \label{fig:humidity}
  \end{subfigure}
  \caption{Annual evolution of (a)~ambient temperature and (b)~relative humidity.}
  \label{fig:weather_con}
\end{figure}
The boundary and initial conditions for the moisture analysis are defined as follows. A beam with an initial relative humidity of 95~\%, uniformly distributed throughout the computational domain, is exposed to the ambient environment. On the outer surfaces, a Robin boundary condition is imposed, characterized by the moisture transfer coefficient $a_\text{hum}$. For simplification, the relative humidity of the ambient air is modeled as a sinusoidal function over the year, parameterized by a mean value $h_\text{mean}$ and an amplitude $h_\Delta$. In the numerical simulation, the beam is exposed to external humidity only after the short-term loading phase has ended (at time $t =14.02$ days). This artificial delay is necessary due to the relatively coarse finite element mesh in the mechanical model (see Section~\ref{MR:sec:SMM}), which would otherwise induce unrealistically large shrinkage-induced cracks if exposure occurred earlier. The beam temperature is prescribed as a time-dependent field, also exhibiting a sinusoidal annual variation, defined by the mean value $T_\text{mean}$ and the amplitude $T_\Delta$. The temperature is assumed to be spatially uniform throughout the beam. The temperature and ambient relative humidity profiles (Fig.~\ref{fig:weather_con}) are then given by the following equations:
\begin{equation}
T(d) = T_\text{mean} + T_\Delta \cos\left(\frac{2\pi}{365}(d - 200)\right) ,
\qquad
h_\text{ext}(d) = h_\text{mean} + h_\Delta \cos\left(\frac{2\pi}{365}(d - 350)\right) ,
\end{equation}
where $d$ is the day of the year ($d=1$ corresponds to January~1) computed as $d = d_0 + t$, where $d_0$ is the day of the year when the experimental simulation begins.

For the calibration analysis, we selected four independent material parameters (assuming $w_f=\kappa$) and five parameters governing environmental loading. These nine parameters and their respective prior probability density functions (PDFs) are listed in Tab.~\ref{MR:tab:params_tm}.

\begin{table}[ht]
    \centering
    \begin{tabular}{cccccc}
         \hline
         Symbol & Parameter & Unit & Prior PDF & Minimum & Maximum  \\
         \hline
         $\mu$ & Water vapour diffusion resistance factor & [-] & Uniform & 300 & 1000  \\
         $Abs$ & Water absorption coefficient  & [$\mathrm{kg\,m^{-2}\,day^{-0.5}}$] & Uniform & 0.4 & 2.0 \\
         $q_c$ & Concrete capillary transport coefficient exp. & [-] & Uniform & 3 & 6  \\
         $\kappa$ & Concrete constant moisture capacity & [$\mathrm{kg\,m^{-3}}$] & Uniform & 100 & 150  \\
         $a_\text{hum}$ & Humidity transfer coefficient & [$\mathrm{kg\,m^{-2}\,day^{-1}}$] & Uniform & 0.1 & 1.0 \\
         $h_\text{mean}$ & Mean external humidity & [-] & Uniform & 0.65 & 0.80  \\
         $h_\Delta$     & Amplitude of external humidity & [-]& Uniform & 0.05 & 0.18 \\
         $T_\text{mean}$ & Mean external temperature & [$\mathrm{^\circ C}$] & Uniform& 5.0 & 15.0  \\
         $T_\Delta$   & Amplitude of external temperature & [$\mathrm{^\circ C}$] & Uniform& 4.0 & 17.0  \\
         \hline
    \end{tabular}
    \caption{Parameters of the moisture transport model and their prior information.} 
    \label{MR:tab:params_tm}
\end{table}

\subsection{Structural mechanics model}
\label{MR:sec:SMM}

The computational model predicting the mechanical response is discretized into 7,880 nodes, each with three degrees of freedom corresponding to displacements along the global coordinate axes. The finite element mesh comprises 6,039 elements of several types. Concrete is modeled with linear hexahedral (brick) elements having a side length of 5~cm. Alternative finite element options, such as quadratic elements or smaller elements with a 3~cm side length, were tested without significant improvement in results. The tendon and the reinforcing bars are modeled using linear truss elements with a length of 2.5~cm. These are connected to the concrete via bond interface elements, with the exception of the anchorage zones, where the tendon is rigidly tied to the concrete using hanging nodes. Furthermore, several simplifications were adopted in the mechanical model. The prestressing tendon layout was simplified from a continuously draped profile (see Fig.~\ref{MR:fig:schema}) to a trapezoidal one, the enlarged cross-section at the anchorage blocks was neglected and the shear stirrups were omitted. Furthermore, because the exact location of the first crack under four-point bending is physically indeterminate, a small geometric imperfection (a notch) was introduced in the constant-moment region to initiate proper crack localization during the simulated short-term loading (see Fig.~\ref{MR:fig:concrete}). The nonlinear analysis is performed via a modified Newton--Raphson method employing a constant elastic stiffness matrix. The iterative procedure utilizes a direct linear solver optimized by Sloan's algorithm and requires a relative convergence tolerance of $0.1 \%$ for both the unbalanced forces and the displacement increments, see~\cite{Patzak:2012:AP}.

\subsubsection*{Concrete}

The behavior of concrete is described by a multi-component constitutive model that combines the reformulated Microprestress-Solidification (MPS) theory for creep with an isotropic damage formulation for tensile cracking, see~\cite{Bazant:1997:JEM, Jirasek:2014:CCC}. The model is represented by five components connected in series: a non-aging elastic spring describing the asymptotic instantaneous elastic deformation; a solidifying viscoelastic Kelvin chain capturing early-age short-term creep; an aging dashpot with microprestress-controlled viscosity representing long-term viscous flow; a shrinkage unit capturing drying-induced volume changes; and a thermal expansion unit. The viscoelastic response is fundamentally defined by the basic creep compliance function $J(t, t')$, which yields the strain produced at the concrete age $t$ by a unit sustained stress applied at the age $t'$, see~\cite{Bazant:1997:JEM}, as:
\begin{equation}
    J(t, t') = q_1 + q_2 \, Q(t, t') + q_3 \ln \left[1 + (t - t')^{0.1}\right] + q_4 \ln\left(\frac{t}{t'}\right) \text{,}
\end{equation}
where $q_1$, $q_2$, $q_3$, and $q_4$ are material parameters and $Q(t,t')$ is a function defined by an integral, see~\cite{Bazant:1997:JEM}. The parameter $q_1$ represents the instantaneous compliance (the inverse of the asymptotic elastic modulus $1/E_0$). The second term is the aging viscoelastic compliance, and the third term represents the non-aging viscoelastic compliance \cite{Bazant:2018}, both of which are approximated in the numerical model by the solidifying Kelvin chain. The fourth term corresponds to a viscous dashpot with age-dependent viscosity $\eta(t)$. The evolution of this viscosity is governed by the differential equation, see~\cite{Jirasek:2014:CCC}:
\begin{equation}
    \dot{\eta}_f + \frac{k_3}{T_0} \left| T \kappa_h\frac{\dot{h}}{h} - \kappa_{\text{T}} \dot{T} \right| \eta_f^{\tilde{p}} = \frac{\psi_S}{q_4} \text{,}
\end{equation}
where $T$ denotes the absolute temperature [K], $T_0 = 298~\mathrm{K}$ is the reference temperature, and $\psi_S$ is a temperature and humidity acceleration factor. The parameter $\tilde{p}$ is set to $1$, ensuring that the governing differential equation becomes linear and can be solved directly. 
The variable $\kappa_h$ takes the value $1$ if a new humidity minimum is reached, and $\kappa_h=k_{hc}$ otherwise. The quantities $k_3$ and $k_{hc}$ are model parameters. The parameter $\kappa_T$ is fixed at the value $0.0202$. Drying shrinkage is governed by the shrinkage coefficient $k_{\text{sh}}$, which proportionally relates the free shrinkage strain rate to the pore relative humidity, i.e., $\dot{\varepsilon}_{\text{sh}} = k_{\text{sh}} \dot{h}$.

The damage extension of the model introduces tensile cracking through a damage formulation with a Rankine definition of equivalent strain \citep{Patzak:2012:AP}.  The equivalent strain $\tilde{\varepsilon}$ is defined as the maximum principal effective stress divided by the elastic modulus $E$:
\begin{equation}
    \tilde{\varepsilon} = \frac{\max(\sigma_{\text{eff},1}, \sigma_{\text{eff},2}, \sigma_{\text{eff},3})}{E},
\end{equation}
where $\sigma_{\text{eff},i}$ ($i=1,2,3$) are the principal effective stresses (including the effects of creep, shrinkage, and thermal deformation) computed from the incremental viscoelastic response. The model utilizes an exponential softening law; once $\tilde{\varepsilon} > \varepsilon_0 = f_{\text{t}} / E$ (where $f_{\text{t}}$ is the concrete tensile strength), the damage parameter $\omega$ is evaluated as:
\begin{equation}
    \omega = 1 - \frac{\varepsilon_0}{\tilde{\varepsilon}} \exp\!\left( -\frac{\tilde{\varepsilon} - \varepsilon_0}{\varepsilon_{\text{c},f} - \varepsilon_0} \right).
\end{equation}
In this equation, $\varepsilon_{\text{c},f}$ is defined as:
\begin{equation}
    \varepsilon_{\text{c},f} = \frac{G_{\text{f}}}{f_{\text{t}} \, h_{el}},
\end{equation}
where $h_{el}$ is the characteristic length of the finite element in the direction of the largest principal effective stress and $G_{\text{f}}$ is the fracture energy. To restore full stiffness after crack closure (upon transition to compression), the principal nominal stresses $\sigma_i$ are obtained by reducing only the tensile components of the principal effective stresses:
\begin{equation}
    \sigma_i = \begin{cases}
    (1 - \omega) \sigma_{\text{eff},i} & \text{if } \sigma_{\text{eff},i} > 0, \\
    \sigma_{\text{eff},i} & \text{if } \sigma_{\text{eff},i} \le 0.
\end{cases}
\end{equation}

\begin{figure}[ht]
    \centering
    \def\svgwidth{0.9\columnwidth}
\begingroup%
  \makeatletter%
  \providecommand\color[2][]{%
    \errmessage{(Inkscape) Color is used for the text in Inkscape, but the package 'color.sty' is not loaded}%
    \renewcommand\color[2][]{}%
  }%
  \providecommand\transparent[1]{%
    \errmessage{(Inkscape) Transparency is used (non-zero) for the text in Inkscape, but the package 'transparent.sty' is not loaded}%
    \renewcommand\transparent[1]{}%
  }%
  \providecommand\rotatebox[2]{#2}%
  \newcommand*\fsize{\dimexpr\f@size pt\relax}%
  \newcommand*\lineheight[1]{\fontsize{\fsize}{#1\fsize}\selectfont}%
  \ifx\svgwidth\undefined%
    \setlength{\unitlength}{406.96901817bp}%
    \ifx\svgscale\undefined%
      \relax%
    \else%
      \setlength{\unitlength}{\unitlength * \real{\svgscale}}%
    \fi%
  \else%
    \setlength{\unitlength}{\svgwidth}%
  \fi%
  \global\let\svgwidth\undefined%
  \global\let\svgscale\undefined%
  \makeatother%
  \begin{picture}(1,0.40438599)%
    \lineheight{1}%
    \setlength\tabcolsep{0pt}%
    \put(0,0){\includegraphics[width=\unitlength,page=1]{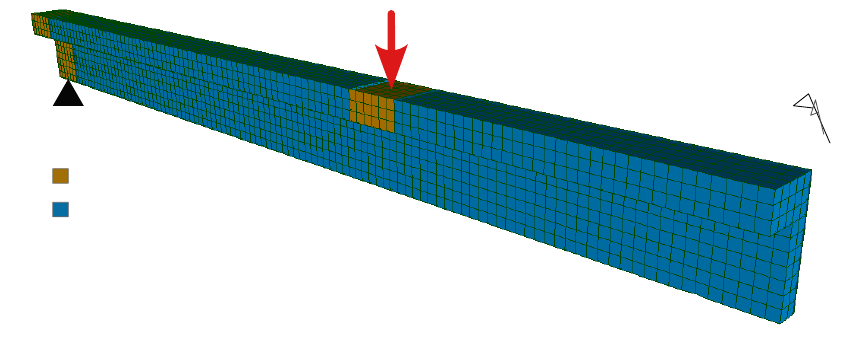}}%
    \put(0.09878626,0.18884661){\color[rgb]{0,0,0}\transparent{0.978342}\makebox(0,0)[lt]{\lineheight{1.25}\smash{\begin{tabular}[t]{l}MPS\end{tabular}}}}%
    \put(0.09981332,0.14886071){\color[rgb]{0,0,0}\transparent{0.978342}\makebox(0,0)[lt]{\lineheight{1.25}\smash{\begin{tabular}[t]{l}MPS + damage\end{tabular}}}}%
    \put(0,0){\includegraphics[width=\unitlength,page=2]{MR-concrete_model.pdf}}%
    \put(0.57537986,0.04391494){\color[rgb]{0.31372549,0.31372549,0.31372549}\transparent{0.95915866}\makebox(0,0)[lt]{\lineheight{1.25}\smash{\begin{tabular}[t]{l}Notch 5 mm\end{tabular}}}}%
    \put(0,0){\includegraphics[width=\unitlength,page=3]{MR-concrete_model.pdf}}%
    \put(0.49704128,0.33904287){\color[rgb]{0,0,0}\transparent{0.978342}\makebox(0,0)[lt]{\lineheight{1.25}\smash{\begin{tabular}[t]{l}Load\end{tabular}}}}%
  \end{picture}%
\endgroup%

    \caption{Concrete finite element mesh and material model assignments for the structural analysis.}
    \label{MR:fig:concrete}
\end{figure}

To account for age-dependent material behavior, we model the evolution of tensile strength $f_{\text{t}}$ and fracture energy $G_{\text{f}}$ as functions of the equivalent hydration time $t_{\text{e}}$, employing a modified formulation from the \emph{fib} Model Code 2010, see~\cite{fib:2013}. From the target 28-day tensile strength $f_{\text{t},28}$, the modified 28-day average compressive strength $f_{\text{cm},28}^{\text{mod}}$ is first back-calculated:
\begin{equation}
    f_{\text{cm},28}^{\text{mod}} = \left( \frac{f_{\text{t},28}}{0.3 \times 10^6} \right)^{3/2} + 8 .
\end{equation}
The average compressive strength continues to develop with the equivalent hydration time $t_{\text{e}}$ (which takes into account the effects of temperature and humidity on the kinetics of hydration) according to the maturity function:
\begin{equation}
    f_{\text{cm}}(t_{\text{e}}) = f_{\text{cm},28}^{\text{mod}} \exp\!\left[ \text{fib}_s \left(1 - \sqrt{\frac{28}{t_{\text{e}}}}\right) \right] ,
\end{equation}
where $\text{fib}_s$ is a parameter controlling the rate of strength development for the specific type of cement. The compressive strength derived from this formulation is then incrementally converted into the age-dependent tensile strength $f_{\text{tm}}(t_{\text{e}})$ utilizing the following relationship:
\begin{equation}
    f_{\text{tm}}(t_{\text{e}}) = 
    \begin{cases}
        0.3 \left(f_{\text{cm}}(t_{\text{e}}) - 8\right)^{2/3} & \text{if } 20 < f_{\text{cm}}(t_{\text{e}}) < 58, \\
        2.12 \ln\!\left(1 + 0.1 f_{\text{cm}}(t_{\text{e}})\right) & \text{if } f_{\text{cm}}(t_{\text{e}}) \ge 58, \\
        0.07862 f_{\text{cm}}(t_{\text{e}}) & \text{if } f_{\text{cm}}(t_{\text{e}}) \le 20.
    \end{cases}
\end{equation}
Finally, the fracture energy evolves proportionally to the tensile strength as:
\begin{equation}
    G_{\text{f}}(t_{\text{e}}) = G_{\text{f},28} \frac{f_{\text{tm}}(t_{\text{e}})}{f_{\text{tm}}(28)} \text{.}
\end{equation}
At the initiation of damage at any given integration point, the variables $f_{\text{t}}(t_{\text{e}})$ and $G_{\text{f}}(t_{\text{e}})$ are locked to their current values, preventing any further age-dependent evolution. As illustrated in Fig. \ref{MR:fig:concrete}, regions of high stress
concentration---specifically the anchorage zone, the supports, and the load application regions---are modeled using a pure MPS formulation without damage extension to prevent numerical singularities.

\subsubsection*{Prestressing tendon}

The constitutive behavior of the 1D prestressing tendon is defined by a von Mises elastoplastic formulation featuring linear isotropic hardening. The kinematic framework relies on the additive decomposition of the total strain into elastic and plastic parts ($\varepsilon = \varepsilon^e + \varepsilon^p$), leading to a simplified 1D yield condition expressed as:
\begin{equation}
     f(\sigma, \bar{\varepsilon}^p) = |\sigma| - \sigma_Y(\bar{\varepsilon}^p),
\end{equation}
where $\sigma = E(\varepsilon - \varepsilon^p)$ is the axial stress and $E$ is the elastic modulus of steel. The yield strength evolves according to the linear isotropic hardening law as:
\begin{equation}
    \sigma_Y(\bar{\varepsilon}^p) = \sigma_0 + H \bar{\varepsilon}^p,
\end{equation}
where $\sigma_0$ is the initial yield stress, $H$ is the hardening modulus, and the cumulative plastic strain is defined as $\bar{\varepsilon}^p = \int |\dot{\varepsilon}^p| \, \text{d}t$. Integration of the elastoplastic model and subsequent stress updates are computed via the radial return mapping scheme \cite{Simo:1998}. Specifically for the prestressing tendon (indicated by the subscript $p$), the constitutive parameters are fixed at $\sigma_{0,p}=1640~\mathrm{MPa}$ and $H_p = 19~\mathrm{GPa}$.

\subsubsection*{Conventional reinforcement}

The constitutive behavior of the conventional reinforcement is governed by the same plasticity framework as the prestressing tendon. Denoting its parameters with the subscript $s$, the hardening modulus is intentionally omitted ($H_s = 0$) to enforce an elastic--perfectly plastic response. Consequently, once the initial yield stress $\sigma_{0,s}=500~\mathrm{MPa}$ is reached, the reinforcement yields at a constant stress limit without any kinematic or isotropic hardening.

\subsubsection*{Bond interface}

The interface mechanics between the reinforcement (both the conventional reinforcement and the tendon) and the concrete matrix are described using the local bond--slip model from the \emph{fib} Model Code 2010, see~\cite{fib:2013}. The formulation is cast in terms of the interface traction vector and the displacement jump vector. A~linear elastic response is assumed in the normal direction, characterized by a stiffness $k_n=6~\mathrm{GPa}$. Conversely, the tangential traction $\tau$ is governed by a four-branch piecewise bond-slip law, evaluated as a~function of the cumulative slip $s$:
\begin{equation}
    \tau(s) =
    \begin{cases}
        \tau_{\max} \left(\dfrac{s}{s_1}\right)^{\alpha} & 0 < s \leq s_1 \quad \,\,\text{(ascending power-law branch),} \\[8pt]
        \tau_{\max} & s_1 < s \leq s_2 \quad \text{(plastic plateau),} \\[8pt]
        \tau_{\max} - (\tau_{\max} - \tau_f) \dfrac{s - s_2}{s_3 - s_2} & s_2 < s \leq s_3 \quad \text{(linear softening),} \\[8pt]
        \tau_f & s > s_3 \quad \quad\quad\text{(residual friction).}
    \end{cases}
\end{equation}
Here, $\tau_{\max}$ is the maximum bond stress, $\tau_f$ is the residual bond stress at pull-out, $s_1$, $s_2$, and $s_3$ are characteristic slip values defining the piecewise transition points, and $\alpha$ is an exponent controlling the ascending branch. To account for the distinct bond characteristics of the tendon (strands) versus ribbed reinforcing bars, two separate parameter sets are defined, denoted by subscripts $p$ and $s$, respectively. In accordance with the \emph{fib} Model Code 2010, the material parameters are fixed as follows: $\alpha_p=0.5$, $s_{1,p}=0.0095~\mathrm{mm}$, $s_{2,p}=0.01~\mathrm{mm}$, $s_{3,p}=0.0105~\mathrm{mm}$, $\alpha_s=0.4$, $s_{1,s}=1~\mathrm{mm}$, $s_{2,s}=2~\mathrm{mm}$, and $s_{3,s}=8~\mathrm{mm}$.

\subsubsection*{Loading}

The numerical beam model is subjected to a loading sequence that precisely replicates the experimental protocol. The procedure initiates with a short-term load applied until the stabilized cracking stage is reached. This is followed by an unloading phase to ensure crack closure prior to the final stage, which consists of a long-term test under a~sustained load. In the numerical model, this sequence is executed through chronologically organized phases governed by distinct load time functions. The simulation initializes 15 days after casting ($t=0$), immediately preceding formwork removal and the application of prestress. Prestressing is introduced by imposing a uniform eigenstrain of $\varepsilon_{p,0} = -6.67 \times 10^{-3}$, which corresponds to a target prestress of $\sigma_{p,0}=1300~\mathrm{MPa}$. To account for immediate and progressive prestress losses not intrinsically captured by the constitutive model, this initial eigenstrain is scaled over time 
as $\varepsilon_{p}(t) = \varepsilon_{p,0}\, f_p(t)$, where the piecewise linear reduction function is
\begin{equation}
    {f_p(t) =
    \begin{cases}
        z_{p,0}\left[1 + \dfrac{t}{14}\,\left(z_{p,14}-1\right)\right], & 0 \leq t \leq 14, \\[10pt]
        z_{p,0}\,z_{p,14}\left[1 + \dfrac{t-14}{86}\,\left(z_{p,100}-1\right)\right], & 14 < t \leq 100, \\[10pt]
        z_{p,0}\,z_{p,14}\,z_{p,100}, & t > 100,
    \end{cases}
    \label{eq:prestress_red}
}\end{equation}
where $t$ is the time in days from the start of the simulation, i.e., from prestressing. The factors $z_{p,0}$, $z_{p,14}$, and $z_{p,100}$ express the retained fraction of prestress ($z = 1$ means no loss). The immediate loss factor $z_{p,0}$ acts at tensioning ($t = 0$), whereas $z_{p,14}$ and $z_{p,100}$ describe the additional losses developed between days 0 and 14 and between days 14 and 100, respectively, each relative to the level at the beginning of its interval. The factors are thus multiplicative.  Together with the prestressing, at $t=0$, the self-weight of the concrete structure (with volumetric density $\rho_c$) is activated under a gravitational acceleration of $g = 10.0~\text{m/s}^2$. To account for the autogenous shrinkage of the concrete, a time-dependent, uniform shrinkage eigenstrain is applied to all normal strain components as follows:
\begin{equation}
    \varepsilon_{\text{sh}}(t) = 10^{-6} \times \left[ -44 - \frac{272}{\pi} \arctan\!\left(\frac{t}{30}\right) \right].
\end{equation}
Throughout the analysis, the model is subjected to the time-varying temperature field described in Section~\ref{MR:sec:MTM}. The thermal response of the materials is governed by a uniform coefficient of thermal expansion $\alpha$, which is assumed to be identical for the concrete, prestressing tendon, and conventional reinforcement.

From a chronological perspective, the experimental tests are implemented in the numerical model as follows. The short-term load is applied at $t = 14$ days via a prescribed vertical displacement $w_{\text{ST}}\, = 24.8~\mathrm{mm}$ at the control node, which governs all load application points. This load is subsequently removed during a controlled unloading phase. Once unloaded, the model advances to the long-term test at $t = 28$ days. The sustained load is represented by a~concentrated vertical force of $45.5~\mathrm{kN}$ applied at the control node, corresponding to the weight of the loading block. Due to double symmetry, a quarter of this force is considered in the numerical analysis.

\subsubsection*{Model parameters}

For the calibration analysis, we selected a total of 21 parameters: ten governing the concrete material model, two pertaining to the reinforcement, four defining the reinforcement–concrete interaction, and five controlling the loading. We summarize these parameters and their respective prior PDFs in Tab.~\ref{MR:tab:params_sm}.
\begin{table}[ht]
    \centering
    \begin{tabular}{cccccc}
        \toprule
        Symbol & Parameter & Unit & Prior PDF & Minimum & Maximum \\
        \midrule

        \multicolumn{5}{l}{\textit{Concrete material model}}\\
        \addlinespace[2pt]
        $q_1$&  Asymptotic instantaneous elastic compliance & [$\mathrm{\times10^{-12}\,Pa^{-1}}$] & Uniform & 8.869 & 35.474 \\
        $q_2$& Aging viscoelastic compliance &[$\mathrm{\times10^{-12}\,Pa^{-1}}$] & Uniform& 70.839 & 283.358 \\
        $q_3$& Non-aging viscoelastic compliance &[$\mathrm{\times10^{-12}\,Pa^{-1}}$] & Uniform& 0.475 & 1.901 \\
        $q_4$& Aging flow compliance &[$\mathrm{\times10^{-12}\,Pa^{-1}}$] & Uniform& 2.220 & 8.879 \\
        $f_\mathrm{t,28}$ & 28-day mean tensile strength & [MPa] & Uniform& 1.6 & 4.5 \\
        $G_\mathrm{f,28}$ & 28-day mean fracture energy &[$\mathrm{J\,m^{-2}}$] & Uniform& 90 & 180 \\
        $fib_s$ & Strength gain parameter & [-] & Uniform& 0.2 & 0.35 \\
        $k_3$ & Viscosity evolution parameter & [-] & Uniform& 5 & 30 \\
        $k_{hc}$ & Viscosity evolution parameter & [-] & Uniform& 0 & 1 \\
        $k_{sh}$ & Drying shrinkage coefficient & [$\times10^{-3}$] & Uniform& 0.8 & 2 \\
        \addlinespace

        \multicolumn{5}{l}{\textit{Reinforcement material model}}\\
        \addlinespace[2pt]
        $E_p$ & Young's modulus of the tendon & [GPa] & Uniform& 193 & 198 \\
        $E_s$ & Young's modulus of reinforcing bars & [GPa] & Uniform& 198 & 204 \\
        \addlinespace

        \multicolumn{5}{l}{\textit{Bond--slip interface model}}\\
        \addlinespace[2pt]
        $\tau_{max,p}$ & Maximum bond stress of the tendon & [MPa] & Uniform& 0.5 & 10 \\
        $\tau_{f,p}$ & Residual bond stress of the tendon & [MPa] & Uniform& 0.05 & 0.15 \\
        $\tau_{max,s}$ & Maximum bond stress of reinforcing bars & [MPa] & Uniform& 5 & 20 \\
        $\tau_{f,s}$ & Residual bond stress of reinforcing bars & [MPa] & Uniform& 1 & 5 \\
        \addlinespace

        \multicolumn{5}{l}{\textit{Loading}}\\
        \addlinespace[2pt]
        $\alpha$ & Coefficient of thermal expansion & [$\mathrm{\times10^{-6}\,K^{-1}}$] & Uniform& 10 & 12 \\
        $\rho_c$ & Concrete volumetric density & [$\mathrm{kg\, m^{-3}}$] & Uniform& 2200 & 2400 \\
        $z_{p,0}$ & Immediate prestress loss factor & [-] & Uniform& 0.85 & 1.0 \\
        $z_{p,14}$ & Prestress loss factor at 14 days & [-] & Uniform& 0.9 & 1.0 \\
        $z_{p,100}$ & Prestress loss factor at 100 days & [-] & Uniform& 0.9 & 1.0 \\
        \bottomrule

    \end{tabular}
    \caption{Parameters of the structural mechanics model and their prior information.}
    \label{MR:tab:params_sm}
\end{table}

\section{Probabilistic calibration}
\label{sec:calibration}

Bayesian inference represents a robust probabilistic framework suitable for calibrating complex, non-linear material models of heterogeneous materials, see~\cite{Kennedy:JRSS:2001}. It updates prior expert knowledge, in this study, modeled as independent probability distributions over feasible parameter bounds,
 using experimental data. Rather than delivering only a single-point estimate, this framework quantifies the remaining uncertainties and mutual correlations of the identified parameters through their joint posterior distribution. The inverse problem of model calibration is solved using Bayes’ formula:
\begin{equation}
    p(X|Z) = \frac{p(Z|X)p(X)}{p(Z)},
\end{equation}
where $X$ represents the vector of unknown material parameters, $Z$ represents the available experimental observations, $p(X)$ is the prior distribution, $p(Z|X)$ is the likelihood function, and $p(X|Z)$ is the joint posterior probability distribution. In Bayes' formula, the term $p(Z)$ acts as the normalizing denominator representing the total probability of obtaining the experimental observations $Z$. Because calculating this marginal likelihood requires solving a computationally prohibitive high-dimensional integral over the entire parameter space $X$, Markov chain Monte Carlo sampling completely bypasses it, since the constant cancels out in probability ratios and simplifies the previous relation to:
\begin{equation}
    p(X|Z) \propto p(Z|X)p(X).
\end{equation}

In this work, we consider a total of $30$ model parameters: $9$ parameters of the moisture transport model, see Tab.~\ref{MR:tab:params_tm}, and $21$ parameters of the mechanical model, see Tab.~\ref{MR:tab:params_sm}. An independent uniform prior distribution within the specified intervals is assumed for all model parameters.  The calibration framework simultaneously employs two sets of experimental measurements: the response from a short-term test, i.e., the force--midspan deflection curve, and the response from a long-term test, i.e., deflection at the midspan over time. Since MCMC algorithms require hundreds of thousands of model evaluations and a single calculation of the finite element (FE) model takes between 1 and 24 hours, the forward model is replaced during calibration by a PCE-based surrogate model.  The entire inverse analysis procedure is described in the paragraphs below and consists of the following steps: (i) construction and validation of the PCE-based surrogate (Section~\ref{subsec:PCE}), (ii) global sensitivity analysis and selection of significant material parameters (Section~\ref{subsec:sensitivity}), (iii) formulation of the likelihood function and sampling of the posterior distribution (Section~\ref{subsec:likelihood}), (iv) verification of the procedure using synthetic data (Section~\ref{subsec:verification}), and (v) calibration using actual experimental data (Section~\ref{subsec:calibration}).

\subsection{Surrogate model based on polynomial chaos approximation}
\label{subsec:PCE}

We approximate the model response to polynomial chaos $Y = \mathcal{M}(X)$ using a series of multidimensional polynomials that are orthogonal with respect to the probability distribution of the input model parameters. The input parameters are first linearly transformed into normalized variables $\xi_i \in [-1, 1]$, $i = 1,\dots,M$ ($M=30$). Since all prior distributions are uniform, the polynomials form an orthogonal basis consisting of Legendre polynomials. Each response component, i.e., the value of force or deflection at a single time step\footnote{The PCE basis remains constant across all time steps.}, is approximated by a separate expansion as
\begin{equation}
    Y \approx \mathcal{M}^{\mathrm{PC}}(\bm{\xi}) = \sum_{\bm{\alpha} \in \mathcal{A}} c_{\bm{\alpha}} \Psi_{\bm{\alpha}}(\bm{\xi}) ,
    \qquad
    \Psi_{\bm{\alpha}}(\bm{\xi}) = \prod_{i=1}^{M} \psi_{\alpha_i}(\xi_i),
    \label{eq:pce}
\end{equation}
where $\bm{\alpha} = (\alpha_1, \dots, \alpha_M)$ is a multi-index specifying the degrees of the one-dimensional Legendre polynomials $\psi_{\alpha_i}$, $c_{\bm{\alpha}}$ are the PC expansion coefficients, and $\mathcal{A}$ is the set of multi-indices. With $30$ input parameters, the number of PCE terms in a full basis with total degree $p$ grows as $\binom{M+p}{p}$, which means that even for low degrees, the number of unknown coefficients exceeds a reasonable number. Therefore, we use a sparse polynomial basis obtained by hyperbolic truncation.
\begin{equation}
    \mathcal{A}^{M,p,q} = \left\{ \bm{\alpha} \in \mathbb{N}^M : \|\bm{\alpha}\|_q = \left( \sum_{i=1}^{M} \alpha_i^q \right)^{1/q} \le p \right\},
    \qquad 0 < q \le 1.
\end{equation}
For $q=1$, we obtain a standard complete PCE basis of total degree $p$. As $q$ decreases, PCE terms describing interactions among many parameters (PCE cross-terms) are simultaneously eliminated, while higher-order terms in individual variables (PCE univariate terms) are preserved. This approach is based on the principle of sparsity of effects, according to which the response of most engineering models is dominated by main effects and low-order interactions, see~\cite{Blatman:2011:JCP}.

\begin{figure}[ht]
    \centering
    \begin{subfigure}{0.48\columnwidth}
        \centering
        \includegraphics[width=\linewidth]{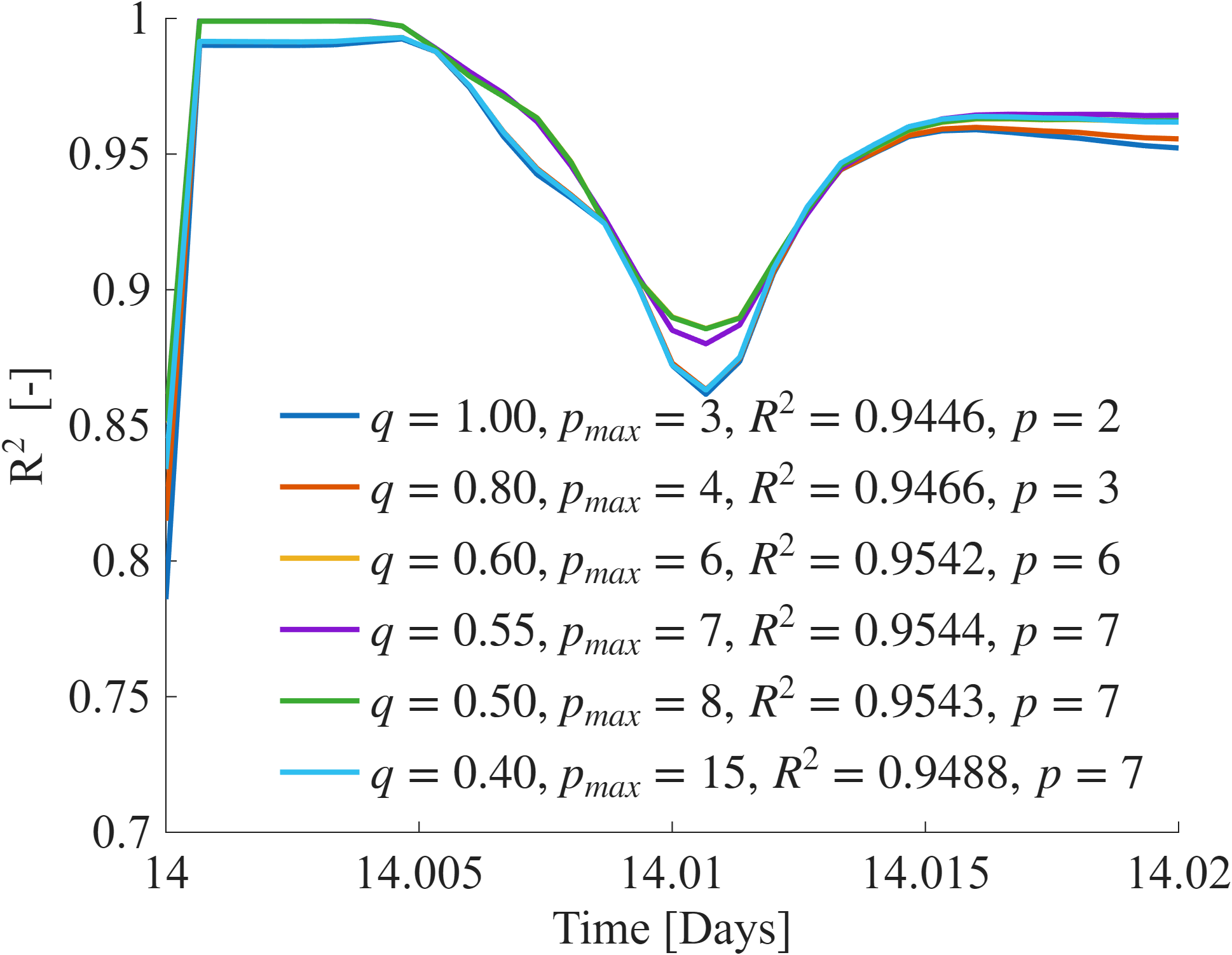}
        (a)
    \end{subfigure}
    \hfill
    \begin{subfigure}{0.48\columnwidth}
        \centering
        \includegraphics[width=\linewidth]{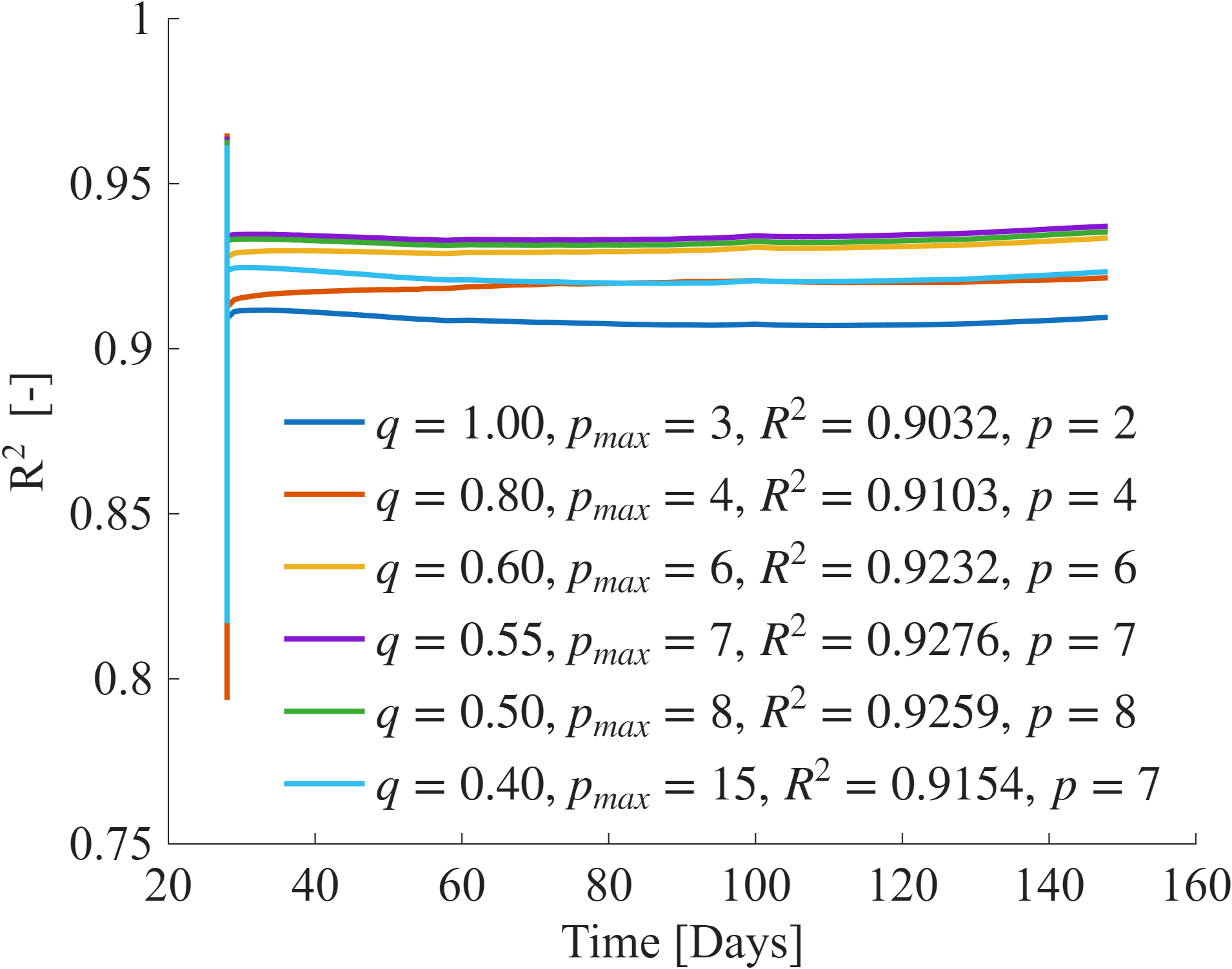}
        (b)
    \end{subfigure}
    \caption{Coefficient of determination, $R^2$, computed for different PCE bases using $10$-fold cross-validation: (a) short-term test, (b) long-term test.}
    \label{fig:crossvalidation}
\end{figure}

The coefficients $c_{\bm{\alpha}}$ are computed non-intrusively via ordinary least squares regression from the responses of the FE model. The design of experiments consists of 20,000 samples generated using the Latin hypercube sampling method, which ensures uniform coverage of the 30-dimensional model parameter space. The prediction quality of the PCE-based surrogate model and the choice of basis parameters ($q$, $p$) are evaluated using $10$-fold cross-validation. The samples are divided into ten disjoint groups, and the model is repeatedly trained on 18,000 training samples and tested on the remaining 2,000 samples. The coefficient of determination is used as an accuracy metric on the test dataset
\begin{equation}
   R^2 = 1 - \frac{\sum_{j} \left( y_j - \hat{y}_j \right)^2}{\sum_{j} \left( y_j - \bar{y} \right)^2},
\end{equation}
where $y_j$ are the responses of the FE model for the test samples, $\hat{y}_j$ are the corresponding PCE predictions, and $\bar{y}$ is the sample mean. The $R^2$ coefficient is evaluated across all 10 testing datasets for each time step. For each pair $(q, p_{\max})$, the degree $p \le p_{\max}$ with the highest value of the average $R^2$ is selected, see Fig.~\ref{fig:crossvalidation}.  In the short-term test, see Fig. $\ref{fig:crossvalidation}$ a), almost perfect agreement ($R^2 > 0.99$) is achieved in the initial elastic phase of loading. The quality of the approximation decreases in the region (around time $t \approx 14.01$ days), where the response is strongly nonlinear; the minimum $R^2$ here ranges between 0.86 and 0.89. In the subsequent phase, $R^2$ stabilizes again at approximately 0.96. In the long-term test, see Fig. $\ref{fig:crossvalidation}$ b), $R^2$ remains nearly constant over time, ranging between 0.91 and 0.94 depending on the chosen PCE basis. The comparison shows that the full PCE basis ($q=1$) is limited by the low degree $p_{\max}=3$ and yields the worst results. Hyperbolic bases with $q \approx 0.5$–$0.6$ allow for the use of higher-degree polynomials with an acceptable number of PCE terms and achieve the best accuracy. Further reducing $q$ ($q = 0.4$) does not improve accuracy because the necessary PCE cross-terms are also suppressed. For both tests, the PCE basis with $q = 0.55$ and degree $p = 7$ is selected as the optimal configuration.

\subsection{Sensitivity analysis}
\label{subsec:sensitivity}

A significant advantage of PCE is that, once the expansion coefficients are computed, the variance decomposition of the response, and thus the Sobol' sensitivity indices, can be determined analytically without requiring additional model evaluations, see~\cite{Blatman:2010:RESS}. Due to the orthogonality of the PCE basis, the response variance is given by the relationship
\begin{equation}
    D = \mathrm{Var}\left[\mathcal{M}^{\mathrm{PC}}\right] = \sum_{\bm{\alpha} \in \mathcal{A} \setminus \{\bm{0}\}} c_{\bm{\alpha}}^2 \, \mathbb{E}\left[\Psi_{\bm{\alpha}}^2\right].
    \label{eq:sen_1}
\end{equation}
Classical first-order Sobol' indices take into account only terms containing a single variable, while total indices include all interaction terms involving all the respective parameter, so their sum generally exceeds one. To facilitate comparison and parameter selection, we therefore use additive Sobol' indices, which are equivalent to Shapley effects for independent input variables, see \cite{Owen:2014:SIAM}), in which the contribution of each interaction term is divided equally among all parameters appearing in it:
\begin{equation}
    S_i^{\mathrm{add}} = \frac{1}{D} \sum_{\bm{\alpha} \in \mathcal{A} \setminus \{\bm{0}\},\ \alpha_i > 0} \frac{c_{\bm{\alpha}}^2 \, \mathbb{E}\left[\Psi_{\bm{\alpha}}^2\right]}{\left| \{ k : \alpha_k > 0 \} \right|},
    \label{eq:sen_2}
\end{equation}
where the denominator $|\{ k : \alpha_k > 0 \}|$ is the number of parameters contained in the term $\Psi_{\bm{\alpha}}$. The additive indices range from $0$ to $1$, and their sum over all parameters equals one; they can therefore be interpreted as the proportion of the response variance corresponding to a given model parameter. The indices are calculated for each time component of the response; the overall significance of the parameter for a given test is then expressed as the average of the indices over all time steps.

\begin{figure}[ht]
    \centering
    \begin{subfigure}{0.45\columnwidth}
        \centering
        \includegraphics[width=\linewidth]{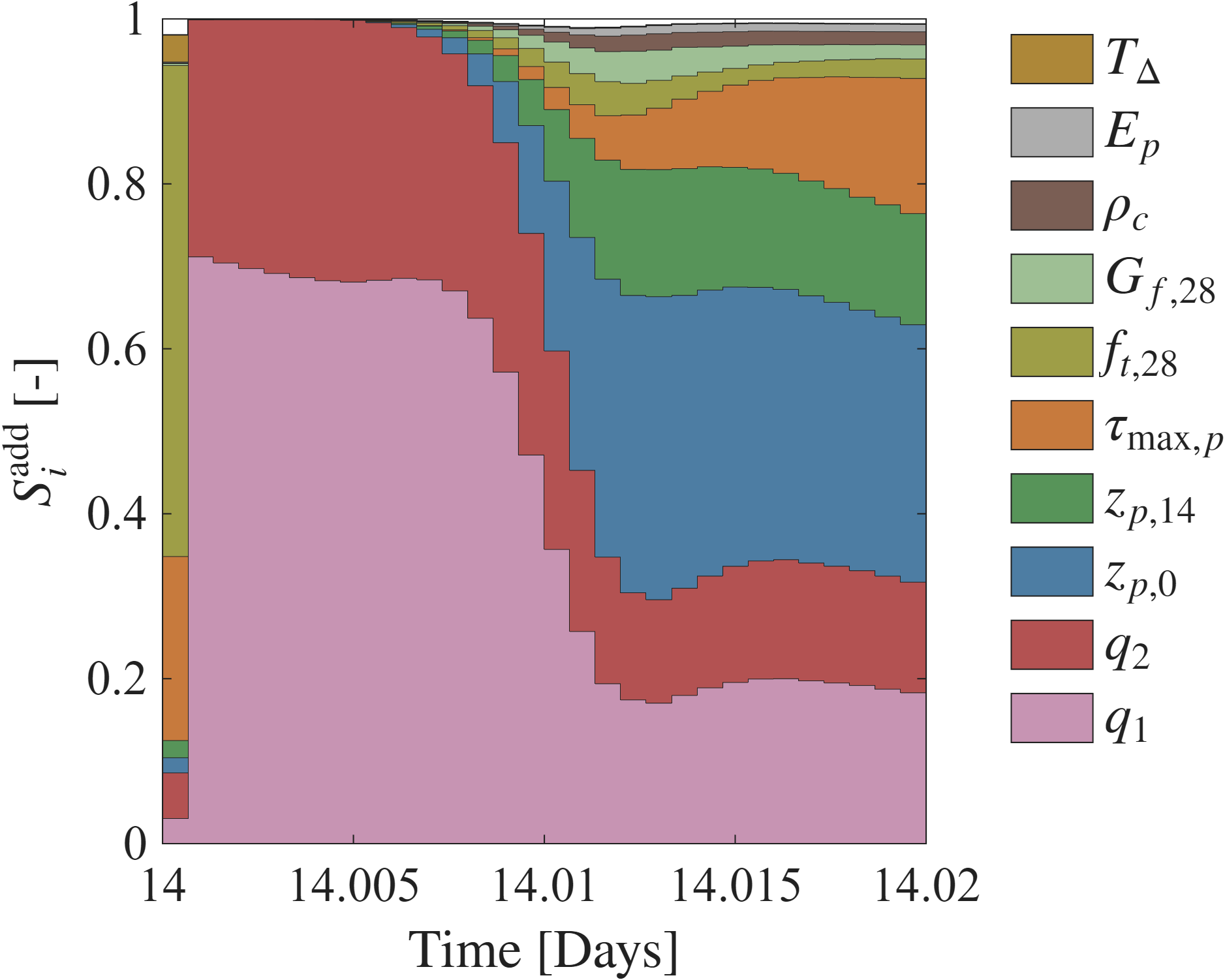}
        (a)
    \end{subfigure}
    \hfill
    \begin{subfigure}{0.45\columnwidth}
        \centering
        \includegraphics[width=\linewidth]{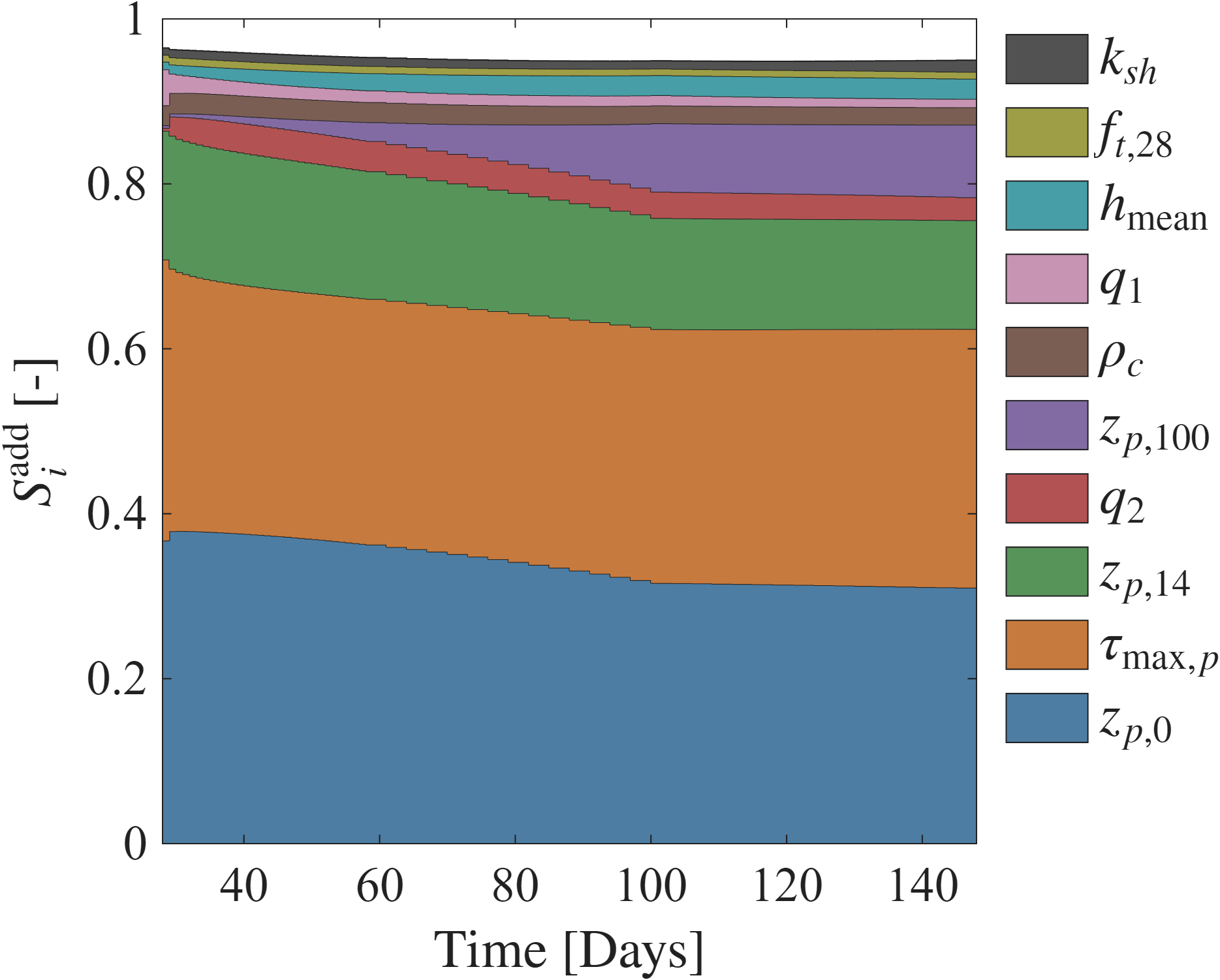}
        (b)
    \end{subfigure}
    \caption{Time-dependent evolution of the Sobol' additive indices for the ten most significant parameters: (a) short-term test, (b) long-term test.}
    \label{fig:GSA_ST_LT}
\end{figure}

The results for the short-term test are shown in Fig.~\ref{fig:GSA_ST_LT}(a). In the elastic phase, the response is governed almost entirely by the compliance parameters $q_1$ and $q_2$, i.e., the asymptotic instantaneous elastic and aging viscoelastic components of the compliance function $J(t,t')$. After cracking, the prestress loss factors $z_{p,0}$ and $z_{p,14}$ become dominant (together about one half of the variance), followed by $q_1$, $q_2$, the maximum bond stress of the tendon $\tau_{\max,p}$, the tensile strength $f_\mathrm{t,28}$, and the fracture energy $G_\mathrm{f,28}$ of the concrete. 
In long-term tests, see~Fig. $\ref{fig:GSA_ST_LT}$(b), the most significant parameters are the immediate prestress loss factor $z_{p,0}$ and the maximum bond stress of the tendon $\tau_{\max,p}$, which together account for approximately two-thirds of the variance in deflection. Other factors include $z_{p,14}$, $q_2$, the long-term prestress loss factor $z_{p,100}$, the density of concrete $\rho_c$ (self-weight), and $q_1$. The influence of $z_{p,100}$ increases until day 100 and remains constant afterwards, which reflects the piecewise linear time function of the prestress losses with a node at 100 days. Parameters describing moisture transport and drying shrinkage (e.g., $h_\mathrm{mean}$, $k_{sh}$) have only a small but nonzero contribution to the variance of deflection. Long-term deflection is therefore primarily governed by the level of prestressing and the bond of the tendon.

\begin{figure}[ht]
\centering
\includegraphics[width=0.8\linewidth]{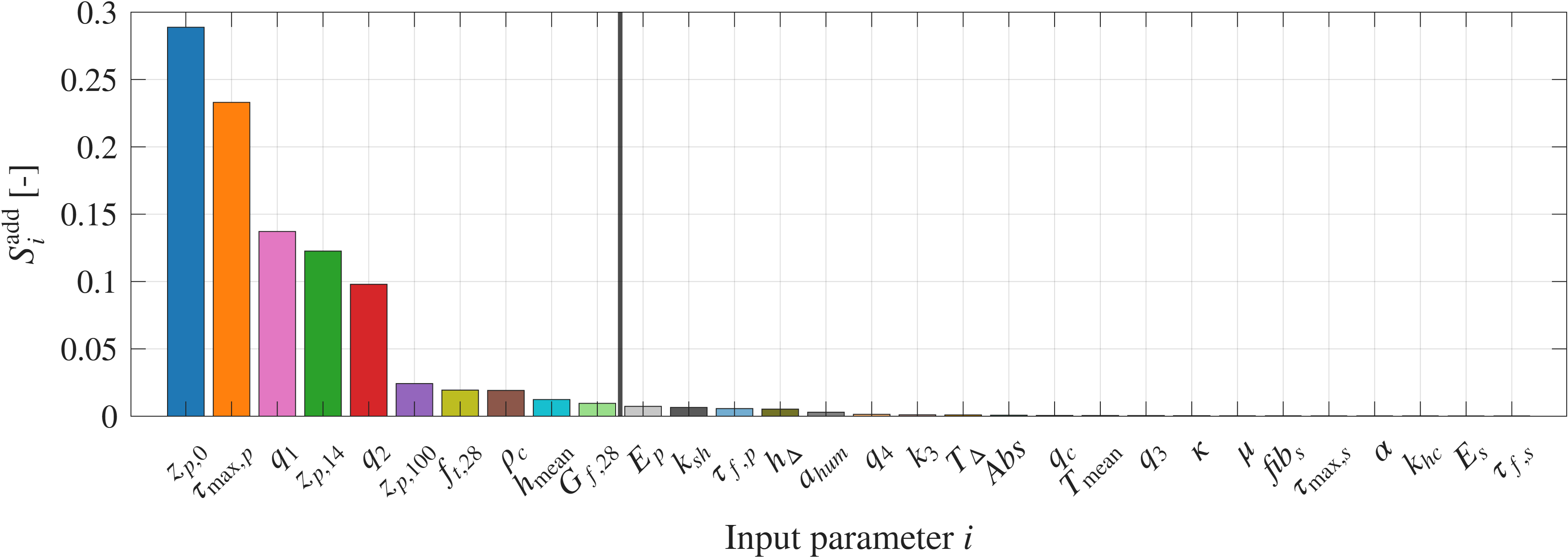}
\caption{Global sensitivity analysis: mean value of additive Sobol' indices for all components of short-term and long-term test response.}
\label{fig:GSA}
\end{figure}
The overall ranking of parameters for both tests, see Fig.~\ref{fig:GSA}, is obtained by averaging the additive indices across all components of both responses. The ten most significant parameters are $z_{p,0}$, $\tau_{\max,p}$, $q_1$, $z_{p,14}$, $q_2$, $z_{p,100}$, $f_\mathrm{t,28}$, $\rho_c$, $h_\mathrm{mean}$, and $G_\mathrm{f,28}$, which together account for more than 95~\% of the response variance. The remaining 20 parameters (e.g., most of the moisture transport parameters, the modulus of elasticity of the reinforcing bars $E_s$, and the bond parameters of the reinforcing bars) together account for less than 5~\% of the variance and are considered practically non-identifiable from these experiments. Further results are therefore presented for the ten parameters listed above.


\subsection{Likelihood function and posterior distribution sampling}
\label{subsec:likelihood}

The discrepancy between the measured data and the model response is described by an additive error. We assume that this error is dominated by the measurement error and neglect both the approximation error of the surrogate model and the model discrepancy; the consequences of this assumption are discussed in Section~\ref{subsec:calibration}. The errors are further assumed to be independent and identically distributed (i.i.d.) with a zero-mean normal distribution. For the short-term test with the monitored force $F$, the standard deviation of the error is $\sigma_{\varepsilon_F} = 2$~kN; for the long-term test with the monitored deflection $u$, it is $\sigma_{\varepsilon_u} = 2$~mm. These values do not represent the sensor accuracy alone; they are of the same order as the cross-validation error of the surrogate model, see Section~\ref{subsec:PCE}, and thus implicitly account for part of the surrogate error. Since the residuals along each measured curve are correlated in time, the i.i.d.\ assumption leads to posterior distributions that are narrower than justified. Consequently, the posterior uncertainties reported below should be interpreted as lower bounds. The likelihood function for joint calibration across both tests is given by

\begin{equation}
    p(Z|X) = \prod_{k=1}^{N_F} \frac{1}{\sqrt{2\pi}\,\sigma_{\varepsilon_F}} \exp\!\left[ -\frac{\left( F_k^{\mathrm{exp}} - F_k^{\mathrm{PC}}(X) \right)^2}{2\sigma_{\varepsilon_F}^2} \right]
    \prod_{l=1}^{N_u} \frac{1}{\sqrt{2\pi}\,\sigma_{\varepsilon_u}} \exp\!\left[ -\frac{\left( u_l^{\mathrm{exp}} - u_l^{\mathrm{PC}}(X) \right)^2}{2\sigma_{\varepsilon_u}^2} \right].
    \label{eq:likelihood}
\end{equation}
where $N_F= 30$ and $N_u = 71$ are the numbers of time steps in the short-term and long-term tests, respectively; the superscript $\cdot^{\mathrm{exp}}$ denotes the measured values, and the superscript $\cdot^{\mathrm{PC}}$ denotes the predictions of the PCE-based surrogate model. 

The posterior distribution is sampled using the Metropolis algorithm with a normal proposal distribution, with the variance set so that the proposal acceptance rate is approximately 30~\%. Due to the expected multimodality of the posterior distribution, a multiple-start strategy is used: ten MCMC independent chains, each of length $10^6$ samples, are started from randomly selected initial points in the prior space.  The initial portion of each chain (burn-in period) is removed from posterior samples. With the accelerated implementation based on the PCE approximation of the forward model, the entire sampling process can be performed on a standard computer in a reasonable amount of time.

\subsection {Bayesian inference from synthetic data (Verification)}
\label{subsec:verification}

Before calibration against experimental measurements, the entire procedure was verified using synthetic data. These data were obtained by solving a full FE model for a selected reference parameter vector (the ground truth), whose values are known. We processed the synthetic data in the same way as the experimental measurements, i.e., using the same likelihood function and the same MCMC settings.

\begin{figure}[h!]
        \centering
        \includegraphics[width=\linewidth]{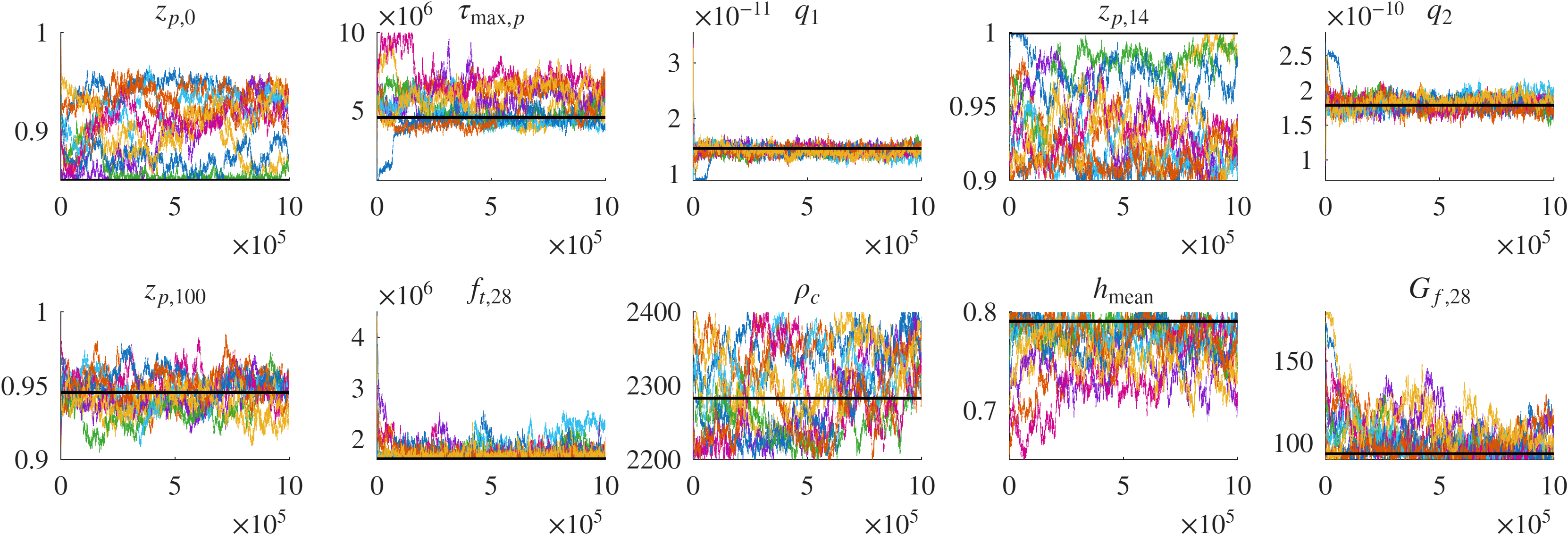}
        \caption{Verification: MCMC chains of the ten most significant parameters across ten independent starts. The black line marks the ground truth value of the given parameter.}
        \label{fig:Verification_multistart_MCMC}
\end{figure}

\begin{figure}
        \centering
        \includegraphics[width=\linewidth]{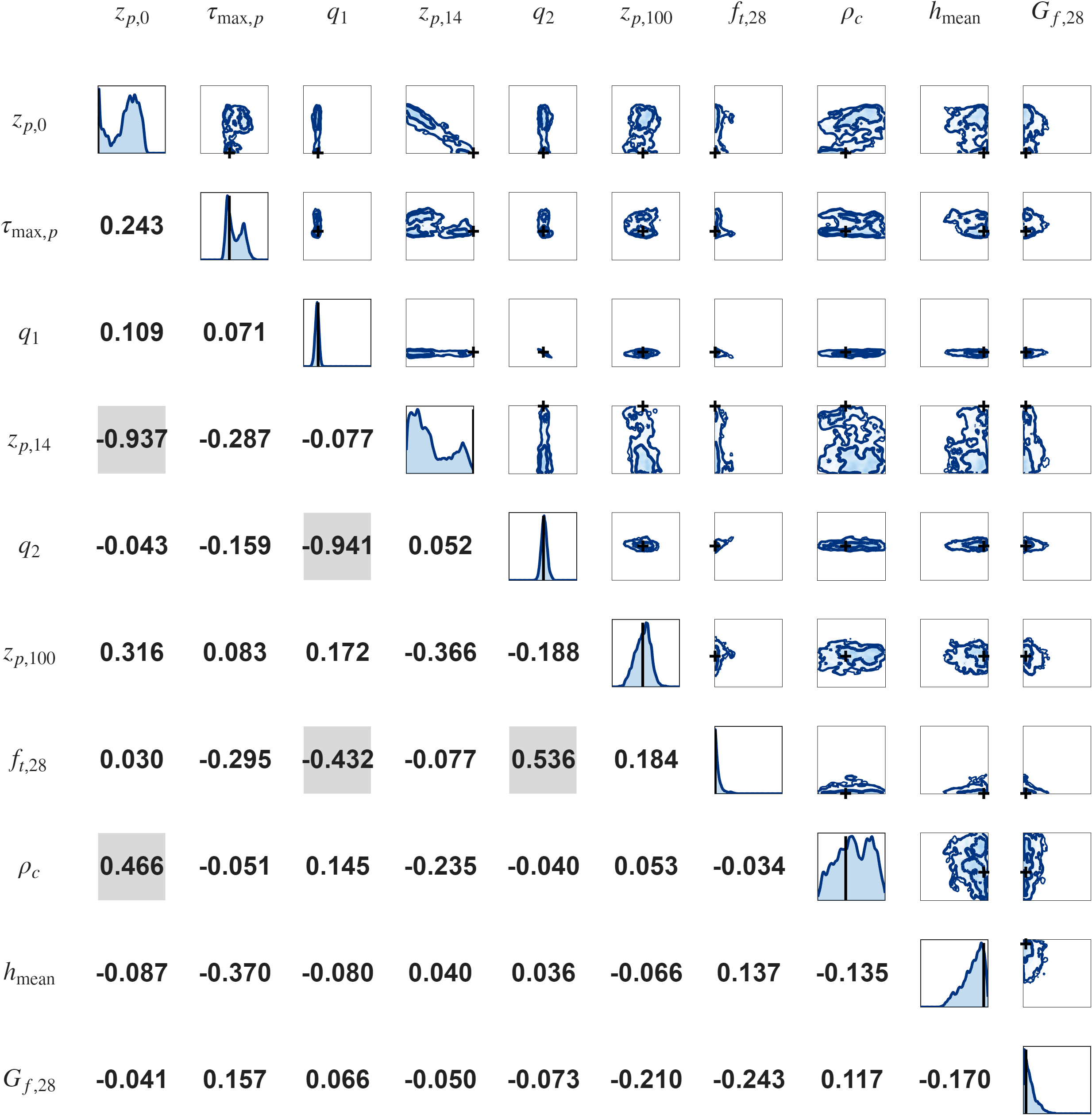}
        \caption{Verification: Parameter marginal probability density functions and mutual correlations for the ten most significant parameters.}
        \label{fig:Verification_multistart_PDF}
\end{figure}

Fig.~\ref{fig:Verification_multistart_MCMC} shows the trajectories of the MCMC chains for the ten most significant parameters, along with the ground truth values (black lines). The parameters $q_1$ and $q_2$ are identified very precisely: after a short initial phase, all chains converge to a narrow vicinity of the reference value. After the initial phase, the chains of $f_\mathrm{t,28}$, $G_\mathrm{f,28}$, and $z_{p,100}$ also remain close to the ground truth, and the chains of $\tau_{\max,p}$ fluctuate in a band slightly above it.
Notably, the reference values of $z_{p,0}$, $z_{p,14}$, and $f_\mathrm{t,28}$ lie on the prior bounds. For $z_{p,0}$ and $z_{p,14}$, the bulk of the marginal posterior does not coincide with the true values, as only their product $z_{p,0}z_{p,14}$ is recovered. Moreover, the chains for $z_{p,0}$, $z_{p,14}$, and $\rho_c$ drift slowly across a large portion of the prior range. For $z_{p,0}$ and $z_{p,14}$, this behavior is driven by their strong negative correlation, see Fig.~\ref{fig:Verification_multistart_PDF}, whereas $\rho_c$ is only weakly constrained and additionally trades off against the prestress level. For the well-identified parameters, the chains overlap well, whereas the slow drift of $z_{p,0}$, $z_{p,14}$, and $\rho_c$ indicates strong autocorrelation and, consequently, a small effective sample size for these parameters.

The marginal posterior probability densities and two-dimensional marginals are shown in Fig.~\ref{fig:Verification_multistart_PDF}. The correlation coefficients in the lower triangular matrix explain the limited identifiability of some parameters. The strong negative correlation between $q_1$ and $q_2$ ($-0.941$) reflects the fact that the stiffness of concrete during a short-term test is determined by a combination of the immediate and aging components of compliance; therefore, the data primarily determine their combination, see Fig.~\ref{fig:GSA_ST_LT}(a). Similarly, the strong negative correlation between $z_{p,0}$ and $z_{p,14}$ ($-0.937$) indicates that 
short-term response depends on the two factors only through their product $z_{p,0}z_{p,14}$, i.e., the
prestress level at the time of the test, see Eq.~\ref{eq:prestress_red}. The moderate positive correlation between $z_{p,0}$ and $\rho_c$ ($0.466$) reflects the balance between the self-weight and the prestressing force: a higher self-weight can be compensated by a lower prestress loss without changing the deflection. 
In addition, $f_\mathrm{t,28}$ shows moderate correlations with $q_2$ ($0.536$) and $q_1$ ($-0.432$).

\begin{figure}[ht]
    \centering
    \begin{subfigure}{0.48\columnwidth}
        \centering
        \includegraphics[width=\linewidth]{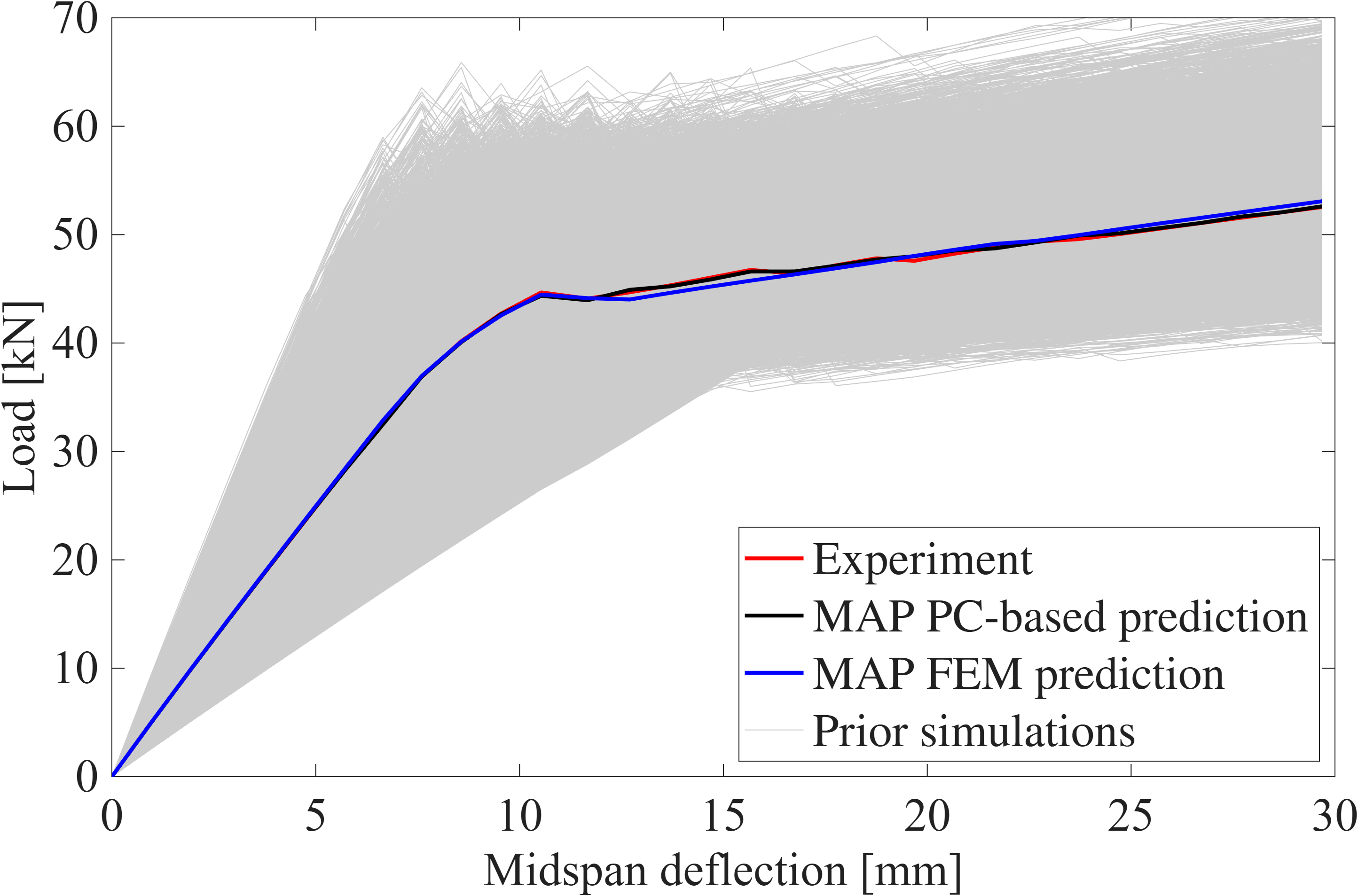}
        (a)
    \end{subfigure}
    \hfill
    \begin{subfigure}{0.48\columnwidth}
        \centering
        \includegraphics[width=\linewidth]{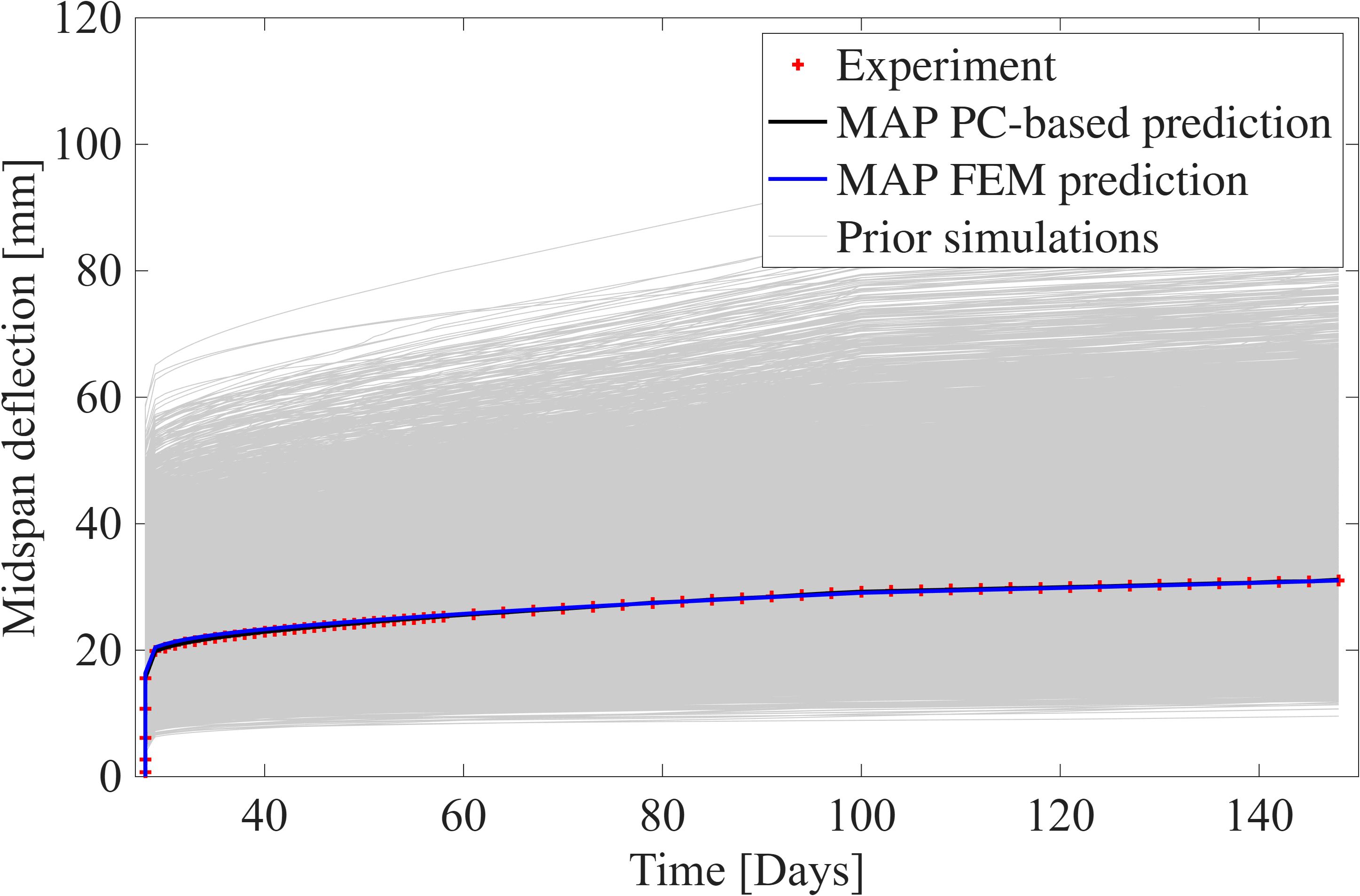}
        \label{fig:verification_LT}
    \end{subfigure}
    \caption{ Verification: Comparison of synthetic experimental data, calibrated PCE-based model and full FE model: a) short-term test, b) long-term test.}
    \label{fig:verification}
\end{figure}

A comparison of synthetic data with the response of both the surrogate model and the full FE model for maximum a posteriori (MAP) density estimation is shown in Fig.~\ref{fig:verification}. The gray curves represent prior simulations and illustrate the prior uncertainty of the predictions. In the short-term test, the response of both the PCE and FE models for the MAP estimate practically coincides with the synthetic data; only minor local deviations of the FE model response appear after cracking (deflection of approximately 11--16~mm). In the long-term test, the responses of both the PCE and FE models coincide with the synthetic data over the entire duration of the test.

\subsection {Bayesian inference from experimental data}
\label{subsec:calibration}

Having successfully verified the parameter identification procedure using synthetic data, we proceeded to calibrate the model against experimental measurements. Our targets were the midspan force-deflection curve from the short-term test and the time-dependent midspan deflection curve from the long-term test. The likelihood function is defined by Eq. $\eqref{eq:likelihood}$ with the same measurement error standard deviations. In contrast to the verification phase, the initial states of the chains are not sampled randomly from the full prior space. Instead, the first chain is initialized using the parameter combination from the experimental design (prior FE model simulations) that minimizes the sum of squared residuals, normalized by the respective measurement standard deviations. This selection criterion is mathematically expressed as:
\begin{equation}
f_{\mathrm{MIN}}(X^{\text{LHS}}) = \sum_{k=1}^{N_F} \left(\frac{F_k^{\mathrm{exp}}-F_k^{\mathrm{FEM}}(X^{\text{LHS}})}{\sigma_{\varepsilon_F}}\right)^2+\sum_{l=1}^{N_u} \left(\frac{u_l^{\mathrm{exp}}-u_l^{\mathrm{FEM}}(X^{\text{LHS}})}{\sigma_{\varepsilon_u}}\right)^2,
\label{eq:fmin}
\end{equation}
where $N_F = 30$, $N_u = 71$, and $X^{\text{LHS}}$ is the vector of prior parameters obtained from LHS, i.e. one parameter combination at which the FE model response is evaluated. The remaining nine chains are initialized by randomly perturbing this starting point using a normal distribution, with a standard deviation equal to 1~\% of each parameter's prior interval width. The other MCMC algorithm settings (the chain length of $10^6$ samples and the type of proposal distribution) are the same as in the verification example. 

\begin{figure}
        \centering
        \includegraphics[width=\linewidth]{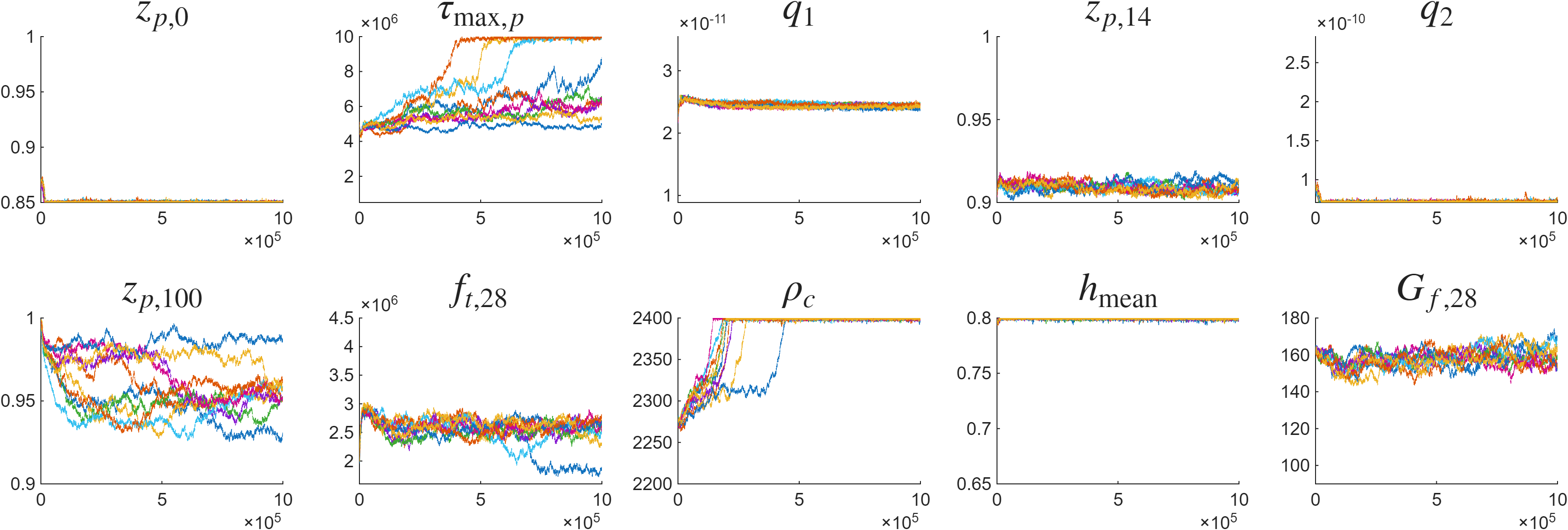}
        \caption{Calibration on experimental
data: MCMC chains of the ten most significant parameters across ten starts.}
        \label{fig:Validation_multistart_MCMC}
\end{figure}

The trajectories of the MCMC chains are shown in Fig.~\ref{fig:Validation_multistart_MCMC}. After a brief initial phase, all ten chains stabilize in the same region and overlap for most parameters. The chains of $\tau_{\max,p}$ and $z_{p,100}$ are not stationary within $10^6$ steps: three chains of $\tau_{\max,p}$ move to the upper bound and do not return, and one chain of $f_\mathrm{t,28}$ leaves the common region near the end. The instantaneous compliance $q_1 \approx 2.4 \times 10^{-11}~\mathrm{Pa^{-1}}$ (i.e., the asymptotic modulus of elasticity $E_0 = 1/q_1 \approx 42$~GPa), the prestress loss factor at 14 days $z_{p,14} \approx 0.91$, the 28-day tensile strength $f_\mathrm{t,28} \approx 2.6$~MPa, and the 28-day fracture energy $G_\mathrm{f,28} \approx 160~\mathrm{J\,m^{-2}}$. Unlike verification, several parameters move to the boundaries of their prior intervals and remain there: the immediate prestress loss factor $z_{p,0}$ and the aging viscoelastic compliance $q_2$ reach the lower bound, whereas the concrete density $\rho_c$ and the mean ambient humidity $h_\mathrm{mean}$ reach the upper bound. Posterior mass concentrated at the prior bounds indicates either too narrow prior intervals or a systematic discrepancy between the model and the experiment, which the calibration compensates for by shifting the parameters to their limits. The direction of these shifts is not uniform: a lower $z_{p,0}$ and a higher $\rho_c$ increase the load effect, whereas a~lower $q_2$ and a~higher $h_\mathrm{mean}$ reduce the time-dependent deformation.

\begin{figure}
        \centering
        \includegraphics[width=\linewidth]{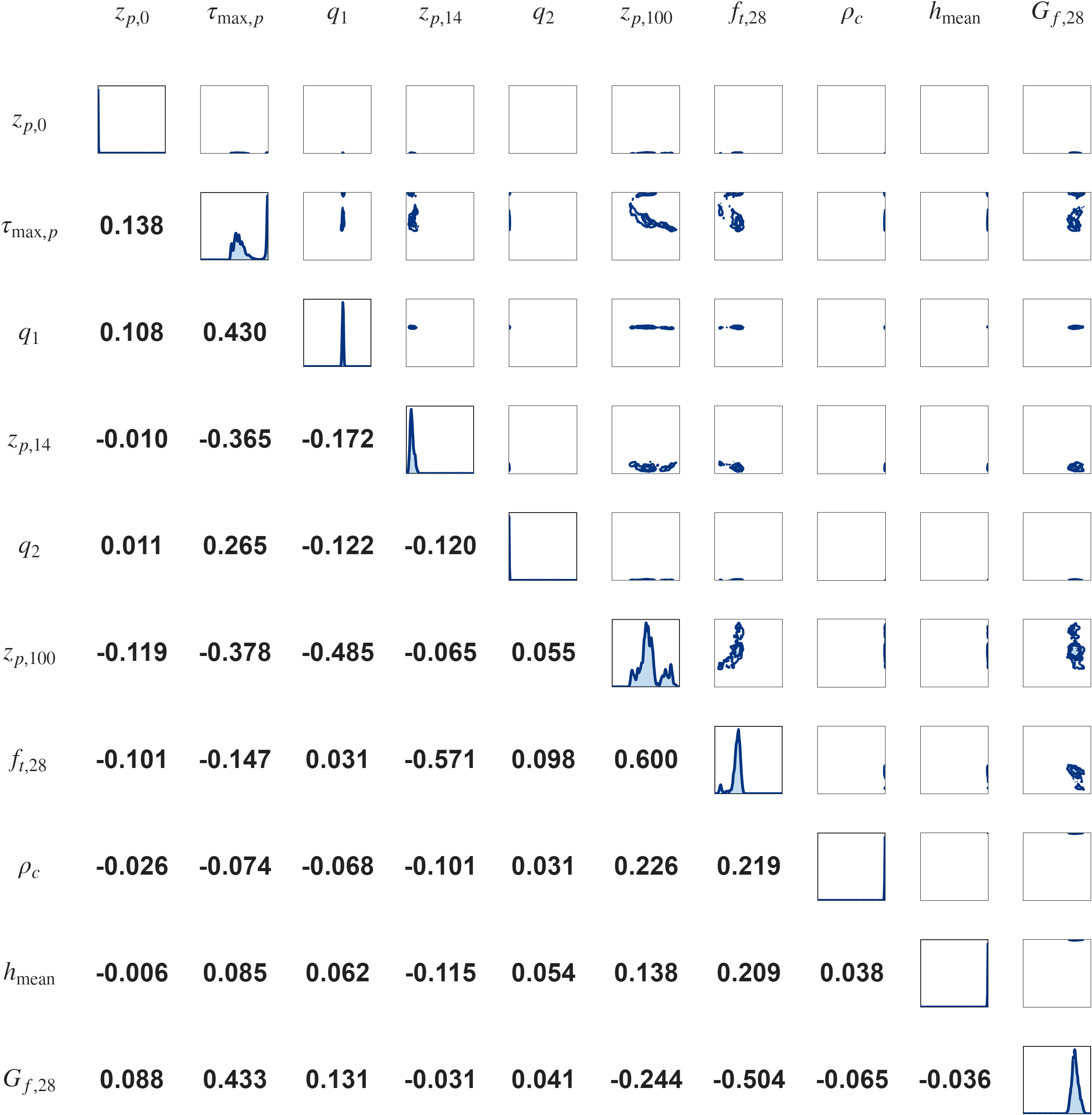}
        \caption{Calibration on experimental
data: Parameter marginal probability density functions and mutual correlations for the ten significant parameters.}
        \label{fig:Validation_multistart_PDF}
\end{figure}

The one- and two-dimensional marginal posterior PDFs are shown in Fig.~\ref{fig:Validation_multistart_PDF}. The densities of $q_1$, $z_{p,14}$, $f_\mathrm{t,28}$, and $G_\mathrm{f,28}$ are narrow and unimodal. In contrast, the density of $z_{p,100}$ is multimodal, which corresponds to the non-converging chains in Fig.~\ref{fig:Validation_multistart_MCMC}. The density of $\tau_{\max,p}$ exhibits a primary peak around $6~\mathrm{MPa}$ and a secondary peak at the upper bound of its prior interval. Finally, the densities of $z_{p,0}$, $q_2$, $\rho_c$, and $h_\mathrm{mean}$ are concentrated at the boundaries of their respective prior intervals. The correlations between the parameters are weaker than those observed during verification, with no correlation coefficient exceeding $0.6$ in absolute value.  This does not mean that the parameters are less dependent: the pairs that were strongly correlated in the verification ($q_1$--$q_2$, $z_{p,0}$--$z_{p,14}$) each have one member fixed at a prior bound, which probably suppresses the correlation. The strongest correlations occur among parameters that influence crack initiation. The negative correlation between $z_{p,14}$ and $f_\mathrm{t,28}$ ($-0.571$) reflects that the cracking load is governed by both the prestressing level at the time of testing and the tensile strength of the concrete: a greater loss of prestress can be compensated for by higher tensile strength. Similarly, the negative correlation between $f_\mathrm{t,28}$ and $G_\mathrm{f,28}$ ($-0.504$) indicates that the data primarily constrain their combination, which governs the post-cracking response. 

\begin{figure}[ht]
    \centering
    \begin{subfigure}{0.48\columnwidth}
        \centering
        \includegraphics[width=\linewidth]{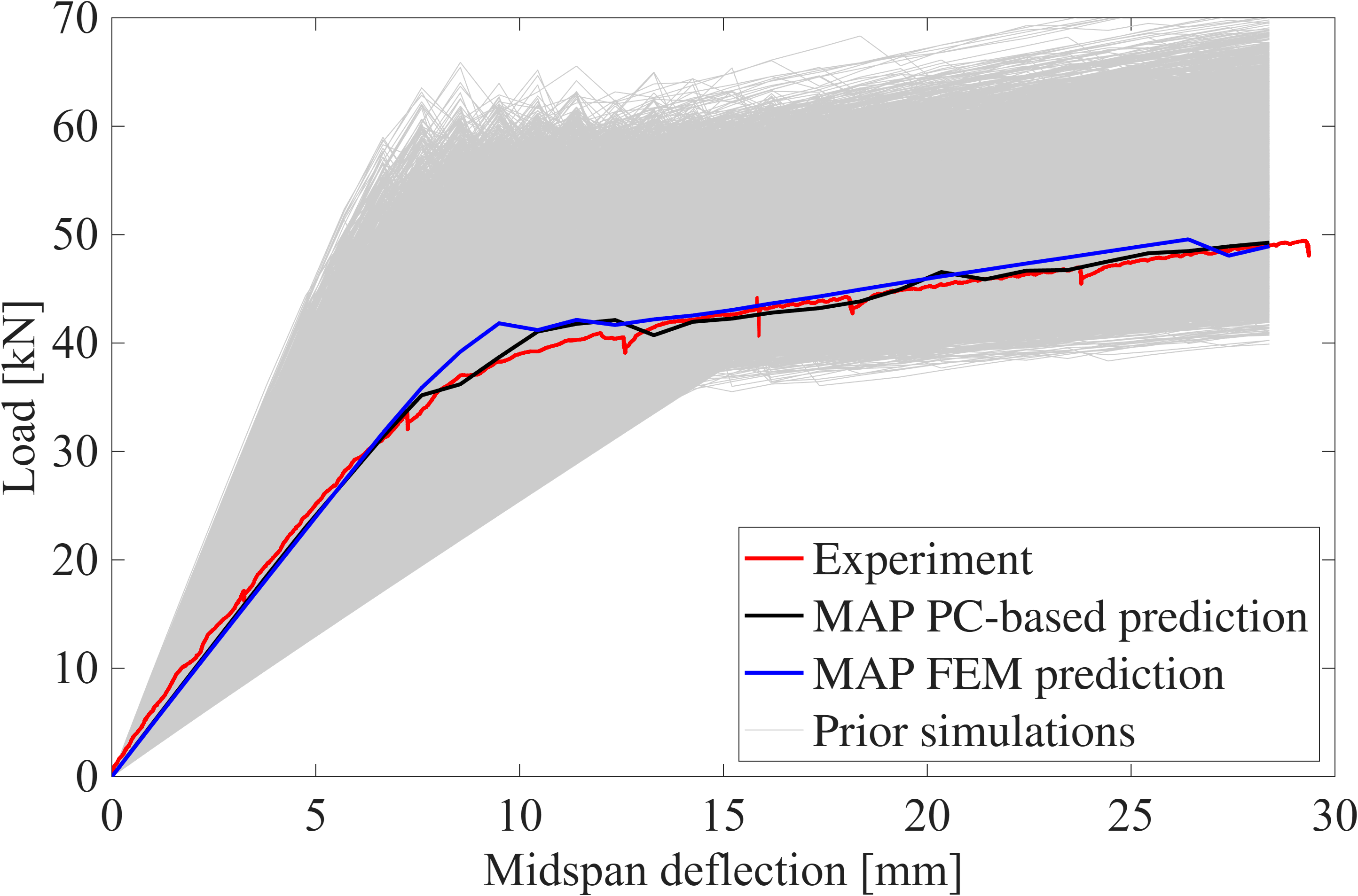}
        (a)
    \end{subfigure}
    \hfill
    \begin{subfigure}{0.48\columnwidth}
        \centering
        \includegraphics[width=\linewidth]{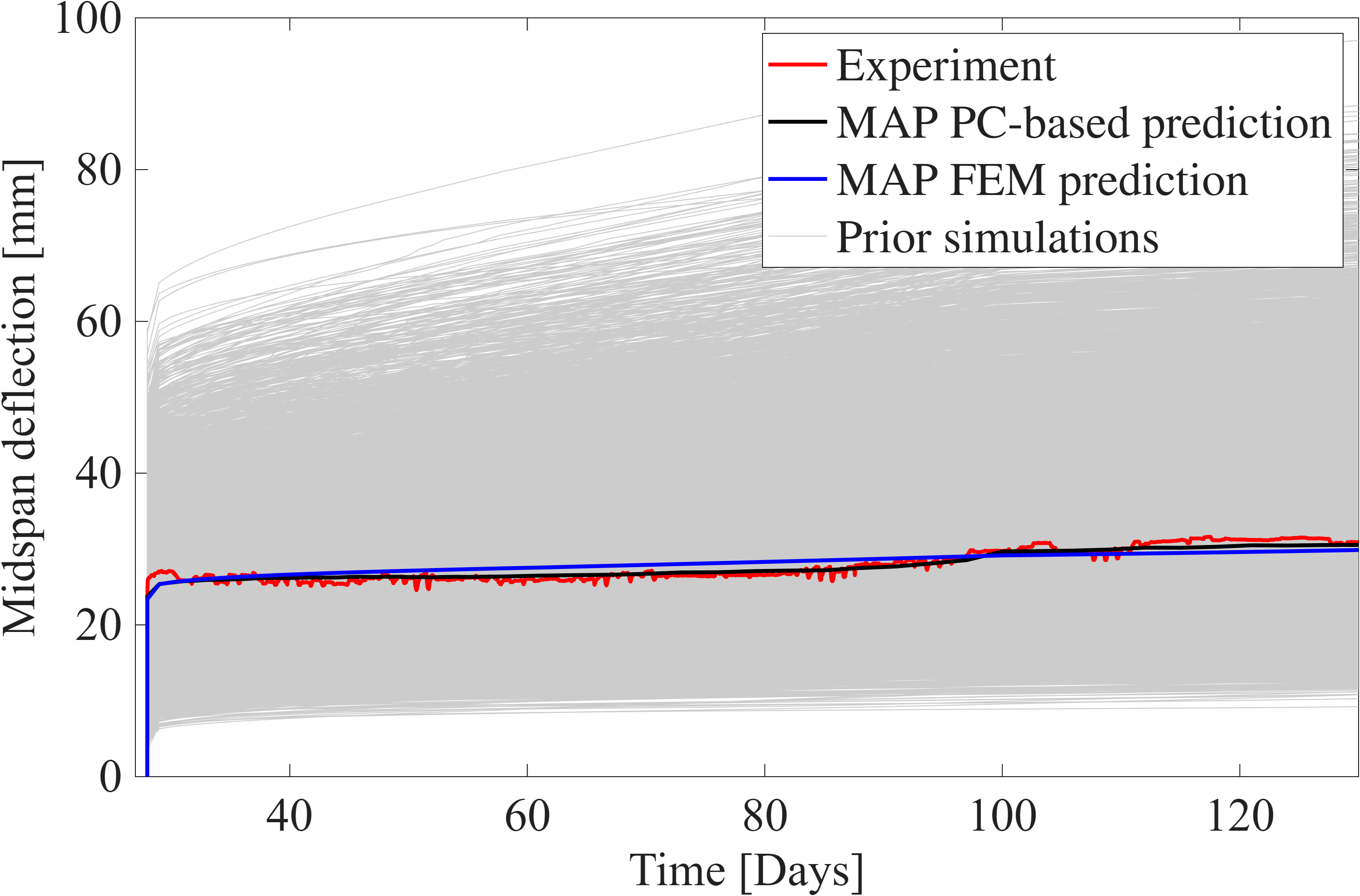}
        (b)
    \end{subfigure}
    \caption{Calibration on experimental
data: Comparison of experimental data, calibrated PCE-based model and full FE model: a) short-term test, b) long-term test.}
    \label{fig:calibration}
\end{figure}

A comparison of the measured data with the responses of the surrogate model and the full FE model for the MAP estimate is shown in Fig.~\ref{fig:calibration}. The gray curves represent prior simulations. When interpreting these results, it should be noted that due to computational constraints, the calibration was performed exclusively using the surrogate model. Consequently, the MAP estimate is determined such that the surrogate response matches the experimental data. Indeed, in both tests, its predictions lie very close to the measured values. The response of the FE model for the same parameter values differs from it by the approximation error of the surrogate model in the vicinity of the MAP estimate; the difference between the black and blue curves in Fig.~\ref{fig:calibration} directly illustrates this error. In the short-term test, see Fig.~\ref{fig:calibration}(a), the surrogate model tracks the measurements across the entire range, while the FE model overestimates the force by up to approximately 4~kN in the crack initiation region (deflection of 8–12~mm). In a long-term test, see Fig.~\ref{fig:calibration}(b), both models capture the increase in deflection from approximately 25 to 30~mm; the FE model response is smoother, but its deviation from the measurement does not exceed $\sigma_{\varepsilon_u} = 2$~mm.

\section{Conclusions}
\label{sec:concl}

A comprehensive probabilistic framework was developed, verified, and applied to identify the material and environmental parameters of full-scale post-tensioned concrete beams using combined laboratory and field loading tests. A sparse PCE surrogate model with hyperbolic truncation ($q = 0.55$) and a polynomial degree of $p = 7$ effectively replaced the computationally intensive nonlinear FE model while maintaining high accuracy in both the linear phase of short-term bending ($R^2 > 0.99$) and the prediction of long-term deflection ($R^2 \approx 0.91$--$0.94$). This enabled extensive MCMC sampling involving millions of iterations. A global sensitivity analysis using additive Sobol' indices demonstrated that, of the original 30 parameters, only 10 account for more than 95~\% of the total variance in the structure’s response. The methodology was first successfully verified on synthetic data, where it reliably reconstructed the reference values and dramatically reduced the prior uncertainty. Subsequent calibration using real experimental data resulted in narrow posterior distributions for the instantaneous yield modulus of concrete ($q_1 \approx 2.4 \times \times 10^{-11}\text{ Pa}^{-1}$), 14-day prestress loss ($z_{p,14} \approx 0.91$), tensile strength ($f_{t,28} \approx 2.6\text{ MPa}$) and fracture energy ($G_{f,28} \approx 160\text{ J/m}^2$). The analysis also revealed significant mutual correlations compensating for the load at the crack initiation threshold, particularly between $z_{p,14}$ and $f_{t,28}$ as well as between $f_{t,28}$ and $G_{f,28}$. The proposed procedure thus provides a reliable basis for the development of a digital twin and the prediction of the service life of critical concrete structures in the nuclear power industry.

\section*{Acknowledgements}
We are grateful to referees for their careful reading and constructive comments.
\section*{Author contribution}
MR: Methodology, Software, Data Curation (Pre- and Post-processing), Investigation, Writing - Original Draft. EK: Methodology, Software, Data Curation (Pre- and Post-processing), Investigation, Writing - Original Draft. JS: Supervision, Funding Acquisition, Writing - Reviewing \& Editing. 
\section*{Funding}
MR and EK appreciate the financial support received from the Technology Agency of the Czech Republic under project TS01030114 - Quality Management System for the Construction of Concrete Structures of the NPP in the Local Conditions of the Czech Republic (SYSBET). JS gratefully acknowledges the financial support from the European Union through the Operational Programme Jan Amos Komenský under project INODIN (CZ.02.01.01/00/23\_020/0008487). 

\section*{Conflict of interest}
 The authors declare no competing interests.


\bibliographystyle{apalike}
\bibliography{liter_JBP}

\end{document}